\documentclass[12pt]{article}

\usepackage[letterpaper,margin=1in]{geometry}
\usepackage{amsmath,amssymb,amsthm,graphicx,booktabs,longtable,array,calc}
\usepackage{setspace}
\usepackage[labelfont=bf,font=small]{caption}
\usepackage[T1]{fontenc}
\usepackage[utf8]{inputenc}
\usepackage{mathptmx}
\usepackage{newunicodechar}
\usepackage{xurl}
\usepackage[numbers,sort&compress]{natbib}
\newunicodechar{⟨}{\ensuremath{\langle}}
\newunicodechar{⟩}{\ensuremath{\rangle}}
\newunicodechar{≈}{\ensuremath{\approx}}
\newunicodechar{×}{\ensuremath{\times}}

\newtheorem{lemma}{Lemma}[section]
\newtheorem{theorem}[lemma]{Theorem}
\newtheorem{corollary}[lemma]{Corollary}
\newtheorem{proposition}[lemma]{Proposition}
\theoremstyle{remark}
\newtheorem{rationale}[lemma]{Rationale}

\usepackage{graphicx}
\newcommand{\fitwidth}[1]{\resizebox{\ifdim\width>\linewidth\linewidth\else\width\fi}{!}{#1}}
\usepackage[hidelinks,breaklinks=true]{hyperref}
\AtBeginDocument{%
  \providecommand{\doi}[1]{}%
  \renewcommand{\doi}[1]{\href{https://doi.org/#1}{https://doi.org/#1}}%
}

\title{\bfseries Frontier-orbital initial states in sample-based quantum
diagonalization: when they help, and how much of the gain is subspace size}

\author{%
  Doyeol (David) Ahn\thanks{Electronic mail: dahn@uos.ac.kr; daveahn@ymail.com}\\[2pt]
  \normalsize\itshape Department of Electrical and Computer Engineering,\\
  \normalsize\itshape University of Seoul, Seoul 02504, Republic of Korea\\
  \normalsize\itshape Singularity Quantum Inc., Newport Beach,
  California 92660, United States}

\date{}

\begin{document}
\maketitle
\onehalfspacing
% Abstract and introduction of the merged manuscript. Both are new. The two
% source manuscripts each opened on a different thing: A on a protocol, B on
% a criterion. The merged opening states one claim, that the value of a
% correlated initial state is decided by whether the single-determinant
% reference is degraded, and that two distinct mechanisms degrade it.

\begin{abstract}
A sample-based quantum diagonalization returns a single energy, and that energy depends at once on the initial state, on the size of the sampled subspace, and on the device. One reported number separates none of the three. We separate them on one problem.

We first ask when a correlated initial state is worth preparing. It is, when the single-determinant reference is degraded along the reaction coordinate, and two mechanisms degrade it: the breaking of an electron pair, and a change of the mean-field solution. Open-shell character alone does not. We separate the two within one molecule, on the one-electron reduction that activates tirapazamine and the anthracycline quinone. Breaking a pair lowers the weight of the aufbau determinant to 0.37, whereas releasing a hydroxyl radical lowers it only to 0.72, and a four-orbital frontier state holds 0.803 $\pm$ 0.004 on both.

In simulated sampling the frontier state halves the energy error at a fixed sample count. At equal subspace dimension, most of that gain is the subspace size a budget returns, not its quality: at the most strongly correlated geometry the split is 89 to 11. The residual averages 8.8 per cent with a row spread of 6.8, and a second active space agrees in sign at its one degraded geometry.

On a trapped-ion and a superconducting device at $K = 1$, with controls matched in two-qubit gate count, the frontier state gives the lower error in all seven systems, and thirteen of fourteen system--device pairs are resolved by paired resampling. At matched dimension a classical selected configuration interaction is more accurate on the superconducting runs, by 2 to 13~mE\textsubscript{h}, so the deficit is in which configurations are reached and not in the diagonalization that follows. The diagnostics ordinarily used to justify a multireference treatment survive neither test.
\end{abstract}

\section{Introduction}

Sample-based quantum diagonalization (SQD) \cite{RobledoMoreno2025} and its Krylov extension (SKQD) \cite{Yu2025} are practical approaches to electronic structure on near-term quantum devices. A quantum circuit is used only to sample electronic configurations. The Hamiltonian is then projected onto the sampled subspace and diagonalized on a classical computer. The same construction has been applied to the linear systems that arise from partial differential equations. The accuracy therefore depends on whether the sampled subspace contains the important configurations of the ground state, and that in turn rests on three choices: the initial state, the active space, and the device. A single reported energy does not separate them, so the reader cannot tell whether it reflects the chemistry, the state, or the noise.

This work separates the three and gives what each is worth. Its primary question is the first of them.

\paragraph{Main results and assumptions.} We report four results. First, whether a correlated initial state repays its preparation cost is decided by whether the single-determinant reference is degraded along the reaction coordinate, and two mechanisms degrade it; open-shell character alone does not. Second, the gain that such a state gives at a fixed sample count is mostly the size of the subspace that a budget returns rather than its quality, and we give the split at the geometry where it can be measured. Third, on a trapped-ion and a superconducting device at $K = 1$, with controls matched in two-qubit gate count, the gain is present in all seven systems and resolved in thirteen of fourteen system--device pairs. Fourth, at the same subspace dimension a classical selected configuration interaction is the more accurate of the two, and we claim no quantum advantage. The assumptions are these. Every active space used here is small enough to diagonalize exactly. That is what makes the error measurable against a reference, and it places these windows in a regime where the classical method is cheap, so no advantage is claimed in them. Every run on a device is at $K = 1$; no Krylov vector is prepared on hardware. The two mechanisms are separated within one molecule, and the generality of that separation across other systems is not established here.

For the initial state the Hartree--Fock determinant is the usual choice, because a single layer of gates prepares it. A correlated state built in a small window of frontier orbitals is also possible, and the author has shown for closed-shell reaction paths that it raises the weight on the exact ground state and lowers the SQD error \cite{AhnALD2026}. We call such a state a frontier state throughout. The windows used here are not canonical frontier orbitals: they are obtained by projection onto the valence atomic orbitals of the reacting atoms \cite{Sayfutyarova2017}, in the basis of the unrestricted natural orbitals of the chosen reference solution, with a fixed count of occupied and virtual orbitals. Fukui's ordering motivates the count and Appendix~\ref{app:noise} gives the argument; the orbitals themselves are those of the projection. Such a state costs more to prepare, and it has not been clear when that cost is repaid. The quality of initial states has been studied for phase estimation \cite{Morchen2024,Fomichev2024}, where the overlap enters the success probability directly. For sampling-based methods the connection is less direct, and a practical criterion has been missing.

Open-shell molecules are the natural place to look for one, since they are common in drug metabolism and in radical chemistry and are often assumed to be hard for a single-determinant reference. On the other hand, open-shell character and multireference character are not the same thing, and a doublet radical can be described very well by one determinant. A criterion that separates the two is therefore what is needed.

We propose one, and we find that it has two parts rather than one. What degrades a single-determinant reference along a reaction coordinate is either the breaking of an electron pair, which leaves the reference qualitatively incomplete, or a change in which mean-field solution the self-consistent field converges to, which leaves the reference qualitatively wrong. The two are different failures and they call for different responses. Neither is implied by the molecule being open-shell.

The system on which we establish this is a step that two classes of anticancer drug share. Tirapazamine is a hypoxia-activated prodrug of the 1,2,4-benzotriazine 1,4-dioxide class \cite{Anderson2005,Anderson2022}. A one-electron reduction gives a radical anion; under hypoxia the protonated radical can lose a hydroxyl radical, and the resulting species are held to initiate the DNA damage that leads to cell death, while in the presence of oxygen the radical is oxidized back to the parent drug. Doxorubicin and the other anthracyclines carry a quinone, which accepts one electron to give a semiquinone and is likewise re-oxidized by O\textsubscript{2}. In both cases the drug cycles between a closed-shell parent and an open-shell radical, and the step is small enough that every quantity still has a reference value. The two drugs are not claimed to share a cytotoxic pathway or a clinical oxygen response.

The step also allows the two mechanisms to be separated inside one molecule rather than across species. Two bond-stretching paths of the protonated tirapazamine radical are followed with the same active-space size, the same orbital basis and the same sampling protocol. Along the first a hydroxyl radical leaves and one unpaired electron moves from the ring to the leaving group; no electron pair is broken, and this is the activation step of the drug. Along the second the C--NH\textsubscript{2} bond breaks homolytically and a pair is broken; this is a controlled positive case and not a mechanistic step. Both paths are open-shell at every geometry. The only difference between them is the chemistry.

The reason to take the comparison to hardware is the size of the problem that follows. The determinant space of an active space grows combinatorially with the number of orbitals, and the windows that a reduction step of a real drug demands pass out of reach of exact diagonalization within a few orbitals of the ones treated here: CAS(15e,13o) holds 2208492 determinants, CAS(19e,17o) holds 472780880, and CAS(21e,19o) holds 6982113996. A sampled subspace does not scale with that number. Three things, moreover, can only be measured on a device. The subspace a run reaches depends on the fraction of bitstrings that survive electron-number post-selection. Noise does not only degrade the result: acting on a seed that carries off-reference weight it enlarges the sampled subspace, and the energy can fall below the noiseless emulation. And the ordering of two initial states can differ between a trapped-ion and a superconducting processor at the same shot count. None of these follows from a noiseless simulation.

The results are of three kinds. On the chemistry, the reduced tirapazamine radical does not dissociate along a single electronic solution, and the barrier must be obtained by converging both solutions at every geometry; for a complex of two open-shell fragments the initial guess decides the answer, a fragment guess lying 36.6~kcal/mol below the default, and neither radical transfers an electron to O\textsubscript{2} on the gas-phase surface; and the diagnostics ordinarily used to justify a multireference treatment are unreliable for either drug in its closed-shell form.

On the initial state, the weight of the aufbau determinant collapses only where a pair is broken, while the frontier state holds a floor almost independent of geometry; in simulated sampling that floor becomes a halving of the energy error and the saving of one Krylov step; and, at equal subspace dimension, most of the gain is the size of the subspace that a fixed budget returns rather than its quality, in the ratio 89 to 11 at the most strongly correlated geometry. The residual of 8.8 per cent, with a standard error of 1.7 over sixteen rows and a row-to-row spread of 6.8, is small and follows the weight; it is of the same sign and size in a second active space that shares only three to five of its directions with the first, at the one geometry there where the aufbau determinant is degraded. Compiling both circuits shows that preparing the frontier state costs 592 two-qubit gates against the $4.7 \times 10^{5}$ of the Krylov vector it saves, both for the term-by-term first-order Trotter scheme of Section~\ref{sec:cost} and not for Hamiltonian simulation in general.

On the measurement, the frontier state gives the lower error in all seven systems on both devices with gate-matched controls, and paired resampling resolves thirteen of the fourteen system--device pairs. At matched subspace dimension a classical selected configuration interaction is nevertheless more accurate than the sampled subspace in every superconducting run, by 2 to 13~mE\textsubscript{h}, and the errors do not cancel in the relative energies along the dissociation path. We do not claim a quantum advantage, and the windows studied here are classically tractable by construction.

That last result is what makes the others interpretable. A classical baseline at the dimension each run actually reaches turns an initial-state comparison into a measurement. Without it a study cannot tell a better initial state from a larger sampled subspace, and a hardware energy below the noiseless emulation will read as a device advantage when it is in fact a sign that the sampled subspace has grown. Four conditions follow, and each is checked classically before a shot is spent: the reference solution is selected by an explicit rule rather than by the default guess, the window is required to contain the reacting bond, the control circuit is matched in two-qubit gate count, and a classical baseline is computed at the dimension each run reaches. A comparison that meets them is interpretable whichever way it comes out, and one that fails any of them can be identified as uninformative in advance. We mark both cases in our own data.

\section{Theory and methods}

\subsection{Reaction coordinates}
\label{sec:coords}

The system is AH$^{\bullet}$(N4), the neutral radical formed when the N4-oxide of the tirapazamine radical anion is protonated. It has the composition C\textsubscript{7}H\textsubscript{7}N\textsubscript{4}O\textsubscript{2}, 93 electrons and a doublet ground state. Two coordinates are scanned. The first is the N5--O6 distance, whose dissociation releases a hydroxyl radical and leaves the closed-shell mono-oxide. This is the step that makes tirapazamine a source of oxidizing radicals \cite{Anderson2022}. The second is the C3--N4 distance, whose dissociation is the homolysis of the bond to the amino group. The second step is not part of the activation mechanism. It is used here as a controlled positive case of electron-pair breaking within the same molecule.

Both scans are rigid. The fragment carried by the moving atom is translated along the axis of the scanned bond, so that the scanned distance is the only internal coordinate that changes. We use the 6-31G basis. We verified that the shape of the dissociation profile is the same in 6-31G, 6-31G* and 6-31+G*.

\subsection{Orbital basis}
\label{sec:orbitals}

A restricted open-shell Hartree--Fock (ROHF) reference keeps the $\sigma$ pair of the scanned bond coupled. As a result it cannot follow a homolysis. We therefore break the spin symmetry deliberately \cite{Noodleman1981}. The $\sigma$ and $\sigma^{*}$ orbitals of the scanned bond are first located by projection. Two target functions are formed, the valence $p$ orbital of each bonded atom directed along the bond axis. They are projected onto the doubly occupied space and onto the virtual space of the ROHF solution, and the leading singular vector of each projection is taken as $\sigma$ and $\sigma^{*}$. The beta $\sigma$ orbital is then rotated by 45 degrees towards $\sigma^{*}$, and the resulting density is used as the initial guess of an unrestricted Hartree--Fock (UHF) calculation. The solution is converged with a second-order solver and is checked for internal stability.

The natural orbitals of the converged UHF density are used as the orbital basis \cite{Pulay1988}. These are denoted UNO. A breaking pair appears among them with occupations close to one, so the scanned bond lies in the frontier window automatically and no orbital is chosen by hand. The active space is the twelve natural orbitals that straddle the occupation crossing, which gives CAS(11e,12o) at every geometry.

\subsection{Initial states and reference state}
\label{sec:states}

The reference state at each geometry is the exact CASCI solution in CAS(11e,12o). Two initial states are compared in the same space. The first is the aufbau determinant, which is the single determinant obtained by filling the natural orbitals in order. The second is the frontier state, defined as the ground state of the four orbitals that straddle the open shell, embedded in the twelve-orbital space with the remaining orbitals doubly occupied or empty. The frontier state is the open-shell analogue of the initial state used in the closed-shell study \cite{AhnALD2026}.

Throughout this work the weight of an initial state is $\gamma_0 = |\langle \Psi_0 | \Psi_{\mathrm{exact}} \rangle|^{2}$, the squared modulus of its amplitude on the exact state of the active space. This is the quantity that enters the bound of Appendix~\ref{app:noise}. The active space contains $\binom{12}{6}\binom{12}{5} = 731{,}808$ determinants at $M_s = 1/2$. All states are computed with a spin-free solver at fixed $M_s$, so the spin of each root was verified rather than assumed. At all ten geometries the aufbau determinant and the frontier state give $\langle S^2 \rangle = 0.7500$, and the exact state gives 0.7500 at nine of them and 0.7528 at 3.00~\AA{} on the C--NH\textsubscript{2} path. The doublet root is therefore followed throughout, and the largest quartet admixture anywhere in this work is below one part in a thousand.

\subsection{Sampling protocol}
\label{sec:protocol}

The weight on the exact state is a proxy. In order to measure the quantity that matters we simulate SKQD classically. From an initial state $|\Psi_0\rangle$ we form the Krylov vectors

\begin{equation}
|\Psi_k\rangle = e^{-i H k \Delta t}\,|\Psi_0\rangle , \qquad k = 0,\ldots,K-1 .
\end{equation}

Determinants are drawn from each vector with probability $|c_d|^2$. The distinct alpha and beta strings of the drawn determinants are collected, and the Hamiltonian is diagonalized in the product space that they span. This is the same subspace construction that is built from hardware bitstrings in practice. The time evolution in (1) is carried out by a Lanczos expansion of the exponential, so no Trotter error enters and the effect of the initial state is isolated from the circuit approximation.

The time step is $\Delta t = 1.0$ in atomic units. The Lanczos expansion uses eighteen vectors with full reorthogonalization; the propagated state is converged, since the result at fifteen vectors overlaps that at twenty-five to within $10^{-8}$. The quoted sample count is the total over the $K$ Krylov vectors, divided equally among them. Every entry is the mean of five independent seeds, and the spread of those five is reported as the error bar. The dimension of the product space reached at each sample count is given with the results, since it is the quantity that determines the classical diagonalization cost.

\subsection{Computational details}
\label{sec:details}

All calculations were carried out with PySCF \cite{Sun2020}. The unpaired-electron index is the measure of Head-Gordon \cite{HeadGordon2003}, evaluated from the natural occupations $n_i$ of the active space as $\sum_i \min(n_i, 2-n_i)$. Spin contamination is reported as $\langle S^2 \rangle$ of the UHF solution.

A second active space is used as a control on the selection rule in Section~\ref{sec:eqdim}, and the hardware runs of Section~\ref{sec:twodevices} are carried out in it. It keeps seven doubly occupied orbitals, the singly occupied orbital and five virtual orbitals of the ROHF reference, ranked by their projection onto the symmetrically orthonormalized $2s$ and $2p$ orbitals of the two atoms of the scanned bond. This gives CAS(15e,13o) with $\binom{13}{8}\binom{13}{7} = 2{,}208{,}492$ determinants at $M_s = 1/2$. Section~\ref{sec:rule} examines this projection rule. The selected orbitals are not contiguous in the index of the reference. At all four geometries at which it was built the exact state in this window gives $\langle S^2 \rangle = 0.7500$. The two windows are compared by the principal angles between them, obtained as the singular values of $C_A^{\dagger} S C_B$ with each set of columns orthonormalized in the overlap metric.

% Section 3 of the merged manuscript, the parts carried from manuscript A.
% A has no LaTeX source, so this text is moved from drug/ms.docx. The prose is
% the author's own and is kept as written; the changes are the conversion to
% LaTeX, the corrections listed in A_corrections.md, and the cross-references
% that the merged structure needs.

\section{Electronic structure of the two paths}

\subsection{Ground states of the two drug classes}
\label{sec:ground}

Both drugs carry multireference character in the neutral molecule. Reduction removes much of it for tirapazamine and little of it for the anthraquinone core, and the character of the neutral molecule is stronger in TPZ (Table~\ref{tab:A1}).

\begin{table}[htbp]
\footnotesize
\centering
\caption{Multireference diagnostics of tirapazamine and the quinizarin core of doxorubicin in their neutral and reduced forms: the UHF spin expectation value, the leading-determinant weight from UNO-CASCI and from CASSCF, and the frontier orbital pair of each species.}
\label{tab:A1}
\resizebox{\textwidth}{!}{%
\fitwidth{\begin{tabular}{lcccccc}
\toprule
Species & UHF $\langle$S$^{2}$$\rangle$ & UNO-CAS & $c_0^2$ (UNO-CASCI) & CASSCF & $c_0^2$ (CASSCF) & Frontier pair \\
\midrule
TPZ, neutral & 1.62 & (10e,10o) & 0.719 & (10e,10o) & 0.755 & 1.769 / 0.237 \\
TPZ radical anion & 1.28 & (7e,7o) & 0.861 & --- & --- & 1.898 / 0.105 \\
TPZH radical & 1.37 & (9e,9o) & 0.823 & --- & --- & 1.897 / 0.102 \\
Quinizarin core, neutral & 1.32 & (14e,14o) & 0.781 & (10e,10o) & 0.822 & 1.898 / 0.106 \\
Semiquinone anion & 1.69 & (13e,13o) & 0.777 & (9e,9o) & 0.867 & 1.921 / 0.088 \\
\bottomrule
\end{tabular}}}
\end{table}

Two features of the table carry over to the rest of this work.

First, the UNO-CASCI diagnostic overestimates the multireference character of every species. Orbital optimization raises $c_0^2$ by 0.036 for TPZ, by 0.041 for the neutral quinone and by 0.090 for the semiquinone. The broken-symmetry solution that generates the natural orbitals is spin-contaminated, and part of the apparent open-shell character is that contamination. In these four species, therefore, a value of $c_0^2$ taken at the UNO-CASCI level sits below the value that orbital optimization gives, and should be read as an indication rather than as a measure of the multireference character. We have not shown that the inequality holds in general.

Second, the two drugs respond differently to the reduction, and the difference is larger than the uncertainty of the diagnostic. At the UNO-CASCI level the weight rises from 0.719 to 0.861 for tirapazamine, while for the anthraquinone core it is unchanged at 0.781 and 0.777. At the CASSCF level, which is available for the quinone in both charge states, the rise is from 0.822 to 0.867. Reduction therefore closes most of the gap to a single-determinant description for tirapazamine and little of it for the quinone. We do not compare the two reduction products to each other by a single number, because the value available for the tirapazamine radical anion is a UNO-CASCI value and the value for the semiquinone is a CASSCF value, and the first paragraph of this section shows that the two differ systematically by 0.04 to 0.09. What the table supports is the weaker and sufficient statement that neither reduction product is strongly multireference in its own window.

The leading-determinant weight $c_0^2$ of this section is not the weight $\gamma_0$ of Section~\ref{sec:states}. The first is the squared coefficient of the largest determinant in a CASCI expansion, and the second is the squared overlap of a prepared initial state with the exact state of the active space. The two coincide only when the prepared state is that determinant.

The adiabatic one-electron reduction energy of the quinone core is $-1.69$~eV at the NEVPT2 \cite{Angeli2001} level, in the gas phase and without zero-point or solvation corrections.

\paragraph{Truncation of doxorubicin to its chromophore.} The quinizarin core is used in place of doxorubicin, which has 68 atoms. The truncation is justified by the spin density of the full radical anion, computed with unrestricted Kohn--Sham B3LYP in 691 basis functions. Of the net spin of 1.000, a population of 1.005 sits on the 21 atoms of the anthraquinone chromophore, including its hydroxyl and methoxy oxygens. The absolute spin population on those atoms is 96.7\% of the total, and the singly occupied orbital carries 97.9\% of its weight there. The largest atomic spin populations are the two quinone oxygens, at 0.184 and 0.180. The daunosamine sugar and the side chain carry no appreciable spin.

\subsection{The reference solution switches along the N--OH path}
\label{sec:switch}

The dissociation of the hydroxyl group from the TPZ radical is the activation step of the drug. Earlier treatments of this step used a single determinant. The result below is that the step is not single-reference along the whole coordinate, and that the reference solution itself changes character partway along it.

On the rigid scan, at a fixed planar geometry, the lowest ROHF solution changes character between 1.70 and 1.80~\AA. The relaxed path of the next section crosses at a longer distance, between 1.85 and 1.95~\AA, because there the hydroxyl rotates out of the ring plane and the two states mix. Below that distance the unpaired electron occupies an out-of-plane ring $\pi$ orbital; above it the electron occupies an in-plane orbital of the leaving hydroxyl. Two-root CASCI with state-specific NEVPT2 places the two states 2.0~kcal/mol apart at 1.80~\AA. The two states do not mix at a planar geometry, because one is out-of-plane and the other in-plane, so the energy profile shows a cusp rather than a barrier.

The default ROHF calculation converges to the ring $\pi$ solution at every distance up to 1.95~\AA. The hydroxyl solution becomes the lower one from 1.90~\AA, by 2.9~kcal/mol there and by 7.7~kcal/mol at 1.95~\AA, and it is reached only from a projected guess. A profile computed from the default solution alone is therefore too high in that interval, and the correlated energies taken from the two references differ by up to 7~kcal/mol at the same geometry.

This is not only a question of which energy is reported. The choice of reference decides whether the multireference character of the path is visible at all.

% --- from manuscript B, section 3.2 ---------------------------------------
We scanned the C3--N4 bond twice with the same active-space size, the same selection rule and the same measurement. In both runs the active space was built by the bond projection of Section~\ref{sec:orbitals}, so the $\sigma$ and $\sigma^{*}$ orbitals of the scanned bond are present in both. The runs differ only in the orbital basis. On ROHF orbitals the weight of the aufbau determinant falls only from 0.928 to 0.886 between 1.35 and 3.00~\AA, and the frontier initial state gains at most 0.012. On broken-symmetry natural orbitals the same weight falls from 0.826 to 0.371, and the frontier state gains 0.426.

The reason is that a restricted open-shell reference keeps the $\sigma$ pair coupled. It cannot represent the radical pair that homolysis produces, so the active space built from its orbitals never sees the correlation. This matters for SQD directly. Sampling can only find configurations that are expressible in the orbital basis it is given. A calculation run on a restricted open-shell basis would appear to converge while being qualitatively wrong.

The two choices are not independent. Table~\ref{tab:three} adds the third combination, in which neither the reference nor the selection is adapted to the reaction. Here the result is not merely an underestimate of the correlation but an erratic path. The weight runs 0.924, 0.925, 0.918, 0.004, 0.894, 0.512 over the six geometries, and the ROHF energy is not monotonic. Every one of these calculations converged. The diagnosis is given in the fourth column: the spin population of the departing amino group jumps from zero to 0.88 and 0.98 and back to zero, so the restricted solution changes physical character between adjacent points of the path, exactly as it does on the N--OH path above. At 2.20~\AA{} the largest CASCI coefficient is 0.614 with two others near 0.3, and the determinant that the index window designates as the aufbau filling is not among the important configurations at all.

\begin{table}[htbp]
\footnotesize
\centering
\caption{The C3--N4 path computed three ways. The first two columns of each block are the weight $\gamma_0$ of the aufbau determinant and of the frontier state on the exact state of that active space. $c_{\max}$ is the largest CASCI coefficient, an amplitude and not a weight, and $s(\mathrm{NH_2})$ the ROHF spin population of the amino group, which diagnoses the character of the reference.}
\label{tab:three}
\resizebox{\textwidth}{!}{%
\fitwidth{\begin{tabular}{lcccccccc}
\toprule
& \multicolumn{4}{c}{ROHF, index window} & \multicolumn{2}{c}{ROHF, bond projection} & \multicolumn{2}{c}{UNO, bond in space} \\
\cmidrule(lr){2-5}\cmidrule(lr){6-7}\cmidrule(lr){8-9}
$r$ / \AA & aufbau & frontier & $c_{\max}$ & $s(\mathrm{NH_2})$ & aufbau & frontier & aufbau & frontier \\
\midrule
1.35 & 0.9239 & 0.9339 & 0.961 & $+0.00$ & 0.9278 & 0.9373 & 0.8255 & 0.8630 \\
1.60 & 0.9246 & 0.9337 & 0.962 & $+0.00$ & 0.9215 & 0.9302 & 0.8128 & 0.8295 \\
1.90 & 0.9184 & 0.9234 & 0.958 & $+0.00$ & 0.9093 & 0.9178 & 0.7785 & 0.8083 \\
2.20 & 0.0044 & 0.0058 & 0.614 & $+0.88$ & 0.9038 & 0.9043 & 0.6776 & 0.8092 \\
2.60 & 0.8938 & 0.8953 & 0.945 & $+0.98$ & 0.9091 & 0.9213 & 0.4967 & 0.7970 \\
3.00 & 0.5120 & 0.8173 & 0.716 & $+0.00$ & 0.8859 & 0.8941 & 0.3711 & 0.7971 \\
\bottomrule
\end{tabular}}}
\end{table}

Adapting the selection alone therefore gives a smooth but uninformative path, and adapting neither gives a path that cannot be interpreted. Only when both the reference and the selection follow the chemistry does the weight behave as a measure of the initial state.

The broken-symmetry solutions are not artifacts of the rotated guess. At the equilibrium geometry a UHF calculation started from the default guess converges to the same solution as the rotated guess, to six decimal places in the energy and with $\langle S^2 \rangle = 1.340$ in both cases. That solution lies 11~kcal/mol below ROHF. At 3.00~\AA{} on the C3--N4 path the rotated guess finds a solution 85~kcal/mol below the one reached from the default guess, so the deliberate rotation is needed there and is strongly preferred variationally.

\subsection{Multireference energetics of the N--OH path}
\label{sec:noh}

The dissociation passes over a barrier of about 16~kcal/mol, which lies 7~kcal/mol above the dissociation limit. The barrier arises from the crossing of the two states of the previous section, and the crossing becomes avoided once the geometry is allowed to relax.

On geometries relaxed at B3LYP/def2-SVP with $d(\mathrm{N-O})$ constrained, the hydroxyl group rotates about $78^{\circ}$ out of the ring plane already at 1.60~\AA. The two states then mix, and the ground state carries both characters between 1.80 and 2.00~\AA. The cusp of the rigid scan is an artifact of the planar constraint.

\begin{figure}[htbp]
\centering
\includegraphics[width=0.78\textwidth]{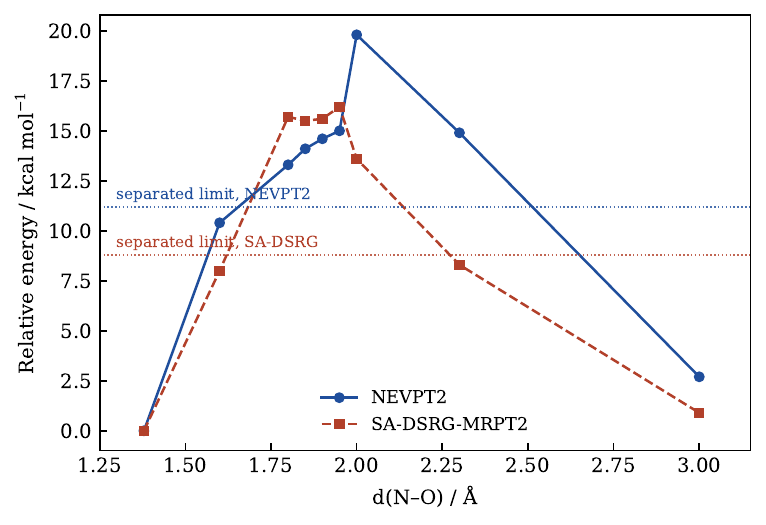}
\caption{N--OH dissociation of the TPZ radical, along the ring $\pi$ reference solution carried through the whole coordinate. Energies in kcal/mol relative to the bound radical, from NEVPT2 and SA-DSRG-MRPT2 single points with the def2-TZVP basis on nine relaxed geometries. The profile obtained by taking at each geometry the solution with the lower CASCI energy differs at 1.90 and 1.95~\AA, where that rule selects the hydroxyl solution; both are tabulated in Appendix~\ref{app:si}. The two methods agree on the dissociation energy and disagree on the position of the maximum, which is where the two reference solutions mix.}
\label{fig:noh}
\end{figure}

The two paths are plotted in Figure~\ref{fig:noh}, which carries the ring $\pi$ solution along the whole coordinate. The rule of selecting at each geometry the solution with the lower CASCI energy gives a different profile at two points, because that rule picks the hydroxyl solution at 1.90 and 1.95~\AA. Both profiles are tabulated in Appendix~\ref{app:si}, and the difference between them is the measure of how much the choice of reference matters. Under SA-DSRG-MRPT2 the two differ by 0.1 and 1.5~kcal/mol at those geometries, so the maximum is 15.7~kcal/mol at 1.80~\AA{} under the lower-CASCI rule and 16.2~kcal/mol at 1.95~\AA{} along the ring $\pi$ solution. Under state-specific NEVPT2 the two differ by 7.2 and 5.9~kcal/mol, and in the opposite direction, so that treatment also moves the position of the maximum. The multistate treatment is therefore the one we take as the reference result: a flat maximum of 15.5 to 16.2~kcal/mol spanning 1.80 to 1.95~\AA{} on either rule, a dissociation energy of 8.8~kcal/mol, and a reverse barrier of about 7~kcal/mol. The reported maximum is that of a constrained relaxed scan and not a characterized transition state.

At 3.00~\AA{} the hydroxyl hydrogen forms a hydrogen bond to the triazine nitrogen at 2.04~\AA. The resulting complex is nearly isoenergetic with the reactant.

B3LYP does not reproduce this profile. In def2-TZVP its dissociation energy is 15.6~kcal/mol and its path carries no maximum above the dissociation limit. Its dissociation energy also changes by 8~kcal/mol between def2-SVP and def2-TZVP, whereas the multireference values change by less than 2~kcal/mol.

\subsection{Back-oxidation by molecular oxygen}
\label{sec:o2}

Neither radical anion transfers its electron to O\textsubscript{2} in the gas phase. The two drugs behave almost identically along the approach coordinate, which is the second result that ties the two classes together.

For TPZ the oxygen molecule approaches the radical anion along the axis used in the hypoxia-selectivity model; for the quinone it approaches end-on, perpendicular to the ring plane above a quinone carbonyl carbon. Both scans are rigid. Energies are relative to $h = 9.0$~\AA, in kcal/mol, and $h$ is measured from the drug to the nearer oxygen atom.

\begin{figure}[htbp]
\centering
\includegraphics[width=0.78\textwidth]{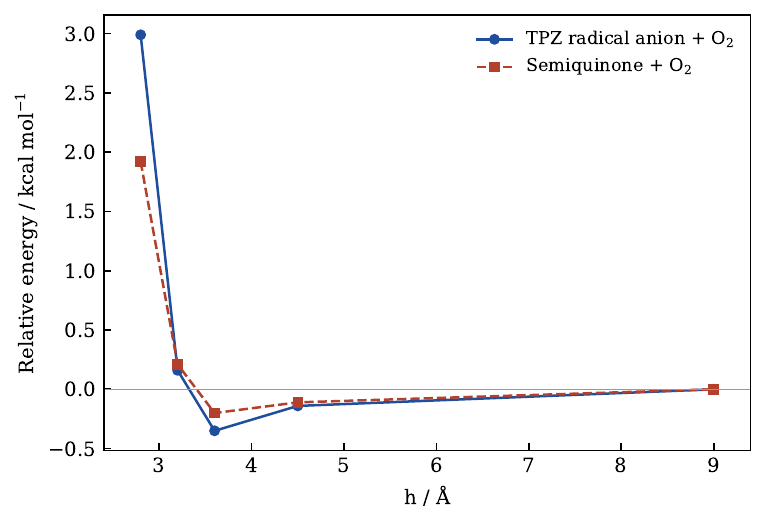}
\caption{Approach of molecular oxygen to the two radicals. Energies in kcal/mol relative to a separation of 9.0~\AA, at five approach distances for each drug, with the separation measured to the nearer oxygen atom. Both scans are rigid. The two curves agree to within 1~kcal/mol at every distance, with a shallow minimum at 3.6~\AA{} and a rise at 2.8~\AA.}
\label{fig:o2}
\end{figure}

The approach curves are plotted in Figure~\ref{fig:o2}. In every calculation the Mulliken charge of O\textsubscript{2} stays within 0.01 of zero and its spin population stays at 2.00. The CASCI solutions are pure doublets, with $\langle S^2 \rangle$ of 0.750 at every point. The three singly occupied natural orbitals, one on the drug and two on O\textsubscript{2}, persist to 2.8~\AA; their occupations spread only from 1.000 and 0.999 to 1.043 and 0.957 in the TPZ case, and from 1.000 and 1.000 to 1.047 and 0.956 in the quinone case. The interaction is of van der Waals strength, with a shallow minimum at 3.6~\AA{} in both systems.

This result is consistent with the gas-phase reduction energy of $-1.69$~eV computed for the quinone core. The electron affinity of O\textsubscript{2} is near 0.45~eV, so the transfer is strongly uphill when no solvent is present. Back-oxidation in a cell is therefore governed by solvent reorganization and by the protein environment, not by the isolated potential energy surface. A static gas-phase calculation of the kind reported here cannot describe it, and we do not claim otherwise.

The leading determinant weight in these complexes is 0.322 to 0.343. The value reflects the multiplet structure of three open shells, not multireference character. The same artifact appeared in both systems, which is why we read the configuration-state-function weight instead.

\subsection{The two paths separate}
\label{sec:paths}

\begin{figure}[htbp]
\centering
\includegraphics[width=\textwidth]{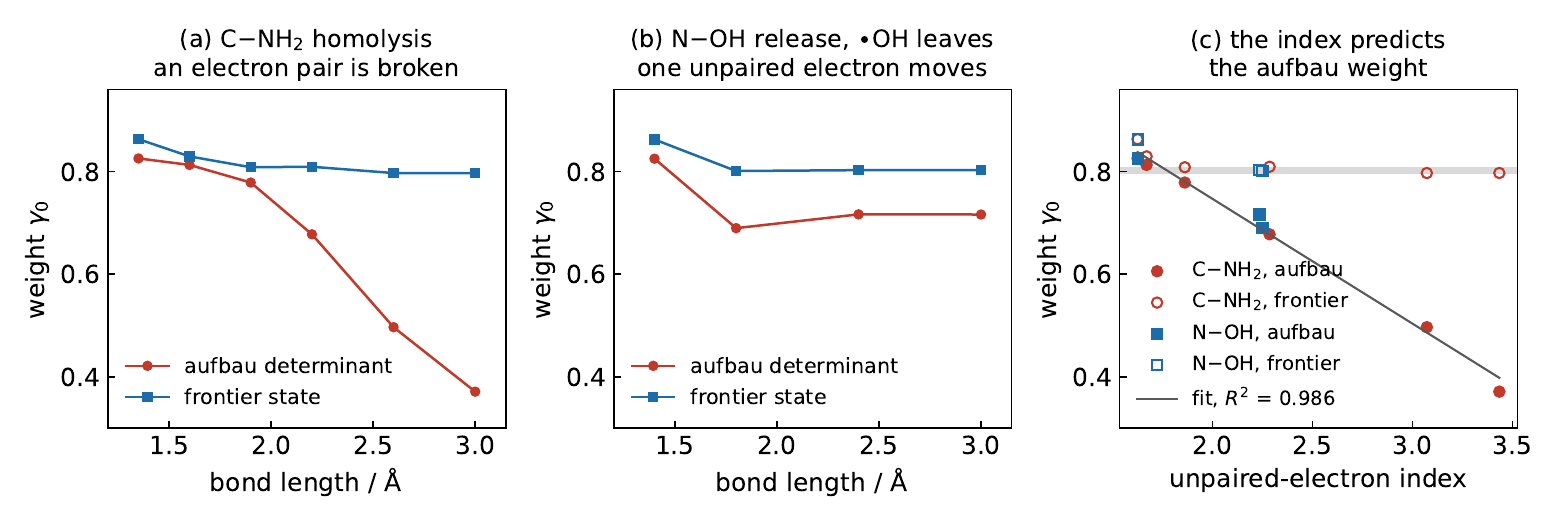}
\caption{Weight $\gamma_0$ on the exact CAS(11e,12o) state along the two paths. (a) Homolysis of the C--NH\textsubscript{2} bond, where an electron pair is broken. (b) Release of a hydroxyl radical, where one unpaired electron moves. (c) The unpaired-electron index predicts the overlap of the aufbau determinant. The gray band is the range held by the frontier initial state.}
\label{fig:floor}
\end{figure}

Figure~\ref{fig:floor} and Table~\ref{tab:overlap} give the result. Both paths start from the same geometry and therefore from the same weight of 0.825. At 3.00~\AA{} the path that breaks an electron pair has fallen to 0.371, and the path that moves a radical has fallen only to 0.716. The first loses 0.45 of weight and the second loses 0.11.

The unpaired-electron index behaves in the same way. It reaches 3.43 on the C--NH\textsubscript{2} path. Breaking one pair in a molecule that already carries one unpaired electron would give three unpaired electrons, so the index has passed that value; the excess reflects further fractional occupations in the ring. On the N--OH path the index saturates at 2.23, which is well short of three. The reason is chemical. The products of the hydroxyl release are a closed-shell molecule and a neutral radical, so one determinant remains dominant. We confirmed this by the spin population, which moves from 0.999 on the ring at 1.40~\AA{} to 0.997 on the leaving hydroxyl at 3.00~\AA{} while the charge on that fragment stays at zero.

Both paths are open-shell at every geometry. Open-shell character therefore does not decide the behavior. Breaking an electron pair does.

\begin{table}[htbp]
\centering
\caption{Weight $\gamma_0$ on the exact CAS(11e,12o) state, the gain from the frontier initial state, and two diagnostics, along the two paths of AH$^{\bullet}$(N4).}
\label{tab:overlap}
\fitwidth{\begin{tabular}{lcccccc}
\toprule
bond & $r$ / \AA & $\langle S^2 \rangle$ & aufbau $\gamma_0$ & frontier $\gamma_0$ & gain & index \\
\midrule
C--NH\textsubscript{2} & 1.35 & 1.340 & 0.8255 & 0.8630 & $+$0.0374 & 1.626 \\
C--NH\textsubscript{2} & 1.60 & 1.202 & 0.8128 & 0.8295 & $+$0.0166 & 1.671 \\
C--NH\textsubscript{2} & 1.90 & 1.587 & 0.7785 & 0.8083 & $+$0.0298 & 1.862 \\
C--NH\textsubscript{2} & 2.20 & 2.297 & 0.6776 & 0.8092 & $+$0.1316 & 2.286 \\
C--NH\textsubscript{2} & 2.60 & 2.510 & 0.4967 & 0.7970 & $+$0.3003 & 3.071 \\
C--NH\textsubscript{2} & 3.00 & 2.544 & 0.3711 & 0.7971 & $+$0.4260 & 3.434 \\
\midrule
N--OH & 1.40 & 1.341 & 0.8250 & 0.8624 & $+$0.0374 & 1.629 \\
N--OH & 1.80 & 2.312 & 0.6897 & 0.8010 & $+$0.1113 & 2.249 \\
N--OH & 2.40 & 2.339 & 0.7165 & 0.8026 & $+$0.0861 & 2.234 \\
N--OH & 3.00 & 2.346 & 0.7162 & 0.8025 & $+$0.0862 & 2.235 \\
\bottomrule
\end{tabular}}
\end{table}

\subsection{The frontier initial state is nearly geometry-independent}
\label{sec:floor}

Over the seven geometries where the aufbau weight is below 0.81, the frontier initial state gives a weight of 0.8025 $\pm$ 0.0044 while the aufbau determinant gives 0.6352 $\pm$ 0.1349. The standard deviation is smaller by a factor of 31, and the two paths and the full range from 1.35 to 3.00~\AA{} are included in that average. These are the empirical mean and spread of the present sample. We do not claim them as a bound that holds beyond the geometries studied here.

The correlated initial state is therefore not best described by an average gain. Its quality is nearly independent of the reaction coordinate over this range, whereas the single determinant degrades steadily. One possible explanation is that the four-orbital window captures the strong correlation created by the stretching bond, and that what remains outside it is weak dynamic correlation spread over the other eight orbitals, which would not depend strongly on the geometry. We offer this as a hypothesis. Testing it would require decomposing the residual correlation, which we have not done.

% Section 4 of the merged manuscript. The closed-shell evidence is carried
% from manuscript A and the open-shell evidence from manuscript B. The verdict
% of Section 4.1 is new: the two manuscripts reached it separately on
% different systems with different diagnostics, and it is stated once here so
% that the two bodies of evidence stand under one claim.

\section{What the diagnostics can and cannot tell}

\subsection{The verdict}
\label{sec:verdict}

A diagnostic is useful only if it distinguishes the cases it claims to distinguish. The diagnostics in common use do not. We show this twice, on two kinds of system and with two sets of indicators. For the closed-shell drug fragments, a leading-determinant weight near 0.81 is produced by dynamical correlation and does not establish static character, and the spin expectation value of an unrestricted solution can be of order $10^{-8}$ in a species that carries real correlation. For the open-shell reaction paths, the spin expectation value is nearly equal at two geometries whose aufbau weights differ by a factor of two. What survives in both settings is narrower than what is usually claimed: a broken-symmetry $\langle S^2 \rangle$, a reference solution that switches along a path, a window test against perturbation theory, and, for the paths, the unpaired-electron index. The two subsections below give the evidence.

\subsection{Closed-shell drug fragments}
\label{sec:closed}

We applied the same protocol to a graded series of four closed-shell molecules, chosen so that the expected answer is known in advance (Table~\ref{tab:A2}).

\begin{table}[htbp]
\centering
\caption{The same diagnostics applied to a graded series of four closed-shell control molecules whose multireference character is known in advance.}
\label{tab:A2}
\resizebox{\textwidth}{!}{%
\fitwidth{\begin{tabular}{lcccc}
\toprule
Molecule & $\langle$S$^{2}$$\rangle$ of the UHF solution & $c_0^2$ & CASCI $-$ reference & Expected character \\
\midrule
Trimethylamine N-oxide & 1 $\times$ 10$^{-13}$ & 0.9998 & $-$0.4 & single reference \\
1,4-cyclohexanedione & 2 $\times$ 10$^{-8}$ & 0.928 & $-$61.9 & dynamical correlation \\
SR4317 & 1.029 & 0.808 & $-$127.3 & aromatic $\pi$, broken symmetry \\
Quinizarin core, neutral & --- & 0.822 & --- & the quinone core of this work \\
\bottomrule
\end{tabular}}}
\par\smallskip\footnotesize Energies in mE\textsubscript{h}, def2-SVP, CAS(10,10) from unrestricted natural orbitals.
\end{table}

Trimethylamine $N$-oxide is the control the protocol must pass. It carries the $N$-oxide group whose one-electron reduction drives tirapazamine chemistry, but it has no aromatic $\pi$ system. The unrestricted solution does not break symmetry, no natural occupation lies between 0.02 and 1.98, and the correlation recovered in the window is 0.4~mE\textsubscript{h}. The diagnostics report nothing, which is the correct answer.

1,4-cyclohexanedione sharpens the reading. Its unrestricted solution is also stable, so $\langle S^2 \rangle$ is $2 \times 10^{-8}$, yet $c_0^2$ falls to 0.928 and the window recovers 61.9~mE\textsubscript{h}. The carbonyl $\pi$ system carries real correlation spread over many configurations. The pair of indicators therefore separates two things that a single number confuses: $\langle S^2 \rangle$ detects a broken-symmetry reference, while $c_0^2$ is depressed by dynamical correlation as well as by static correlation.

SR4317, the two-electron reduction product of tirapazamine, was intended as a second single-reference control and fails in that role. Its unrestricted solution breaks symmetry with $\langle S^2 \rangle = 1.029$, $c_0^2$ is 0.808, and five natural occupations are fractional, the most extreme pair being 1.745 and 0.255. Orbital optimization reduces that pair to 1.869 and 0.141, which already suggests that the unrestricted natural orbitals overstate the static character.

A window test settles the question. We computed CASSCF and NEVPT2 in two window sizes, six and ten orbitals, for SR4317 and for the quinizarin quinone core. Enlarging the window lowers the CASSCF energy by 61.8~mE\textsubscript{h} for SR4317 and by 54.3~mE\textsubscript{h} for quinizarin, but it changes the NEVPT2 total energy by only $-4.4$ and $+5.5$~mE\textsubscript{h}. Correlation moves from the perturbative correction into the variational space and the total stays put. This is the behaviour expected when the correlation is largely dynamical. It is evidence and not a proof: a reference that was qualitatively wrong in the smaller window would not reproduce its own NEVPT2 total to five mE\textsubscript{h}, but agreement of the two totals does not by itself exclude static correlation that both windows describe equally poorly.

The consequence for this work is specific, and it narrows a claim rather than supporting one. The aromatic $\pi$ systems of both drugs return $c_0^2$ near 0.81, and that value does not establish strong static correlation. Nor does opening a single shell change the picture: the semiquinone returns a CASCI change of 59.2~mE\textsubscript{h} against an NEVPT2 change of 2.3~mE\textsubscript{h}, to be compared with 50.8 and 0.3~mE\textsubscript{h} for the neutral core. The static character in these systems is confined to two situations, the N--OH dissociation of tirapazamine of Section~\ref{sec:switch}, where the reference solution switches and the unrestricted solution breaks symmetry, and the semiquinone--oxygen complexes of Section~\ref{sec:o2}, where three shells are open and the doublet requires spin coupling. For a closed-shell aromatic drug fragment, $c_0^2$ and the natural occupations should not be used alone.

\subsection{Open-shell paths: the unpaired-electron index}
\label{sec:index}

% --- from manuscript B ---------------------------------------------------
Three diagnostics are available in practice before any sampling is attempted. Their ability to predict the aufbau weight differs greatly. Over the ten geometries of Table~\ref{tab:overlap}, the unpaired-electron index of the active space gives $R^2 = 0.986$, the same index evaluated on the UHF natural occupations gives $R^2 = 0.770$, and the spin contamination $\langle S^2 \rangle$ of the UHF solution gives $R^2 = 0.614$.

The spin contamination is the weakest of the three, which is worth emphasizing because it is the quantity usually reached for first. At 3.00~\AA{} the two paths have $\langle S^2 \rangle$ of 2.544 and 2.346, which are nearly equal, while their aufbau weights are 0.371 and 0.716. On the other hand the unpaired-electron index places both bonds on one line. The index that is evaluated from the UHF density alone requires no CASCI, which is what would make a screen practical, but its predictive value has not been established beyond the two paths studied here.

The two indices differ in what they can be used for, and the difference matters more than the two coefficients suggest. The quantitative relation, $R^2 = 0.986$, belongs to the index evaluated on the CASCI natural occupations. That index requires the solution one is trying to approximate, so it diagnoses a path after the fact rather than screening it in advance. A screen that could be applied before any quantum resource is committed would instead use the index evaluated on the broken-symmetry UHF occupations, since that requires one unrestricted calculation and no CASCI. Over the ten geometries of this study the linear fit of the aufbau weight on that index gives $R^2 = 0.770$, with a slope of $-0.158$ per unpaired electron and a residual standard deviation of 0.076. The fit is therefore indicative rather than quantitative, and we do not propose a numerical threshold from it. In particular the index also rises by about 0.6 along the N--OH path, where the weight is retained, so the increase alone does not identify a broken pair. Establishing a predictive screen at UHF cost is left for future work, and would require a larger and more diverse set of reactions than the two studied here.

\subsection{What the two settings have in common}
\label{sec:common}

The failure is the same in both settings, although the indicators differ. A single number computed at the reference geometry, whether $c_0^2$ or $\langle S^2 \rangle$, is read as a property of the system when it is a property of the system in one orbital basis at one geometry. The diagnostics that survive are those that compare: a window against a larger window, a reference solution against the other solution, a geometry against the next geometry along the path. None of them is more expensive than the ones they replace.

% Section 5 of the merged manuscript. the first and third subsections come from
% manuscript B, 5.2 merges B's proof with A's orbital populations, and 5.4
% comes from manuscript A. This is the section in which the two manuscripts
% genuinely said the same thing, and it is now said once.

\section{Choosing the active space}

\subsection{An index window does not contain the reacting bond}

% --- from manuscript B, section 3.1 --------------------------------------
Frontier active spaces are usually built from the orbitals that surround the highest occupied level, in the spirit of frontier-orbital theory \cite{Fukui1952}. Automated procedures for choosing an active space select it by a measure evaluated at one geometry \cite{Stein2016,King2021}. We first show that the index prescription fails on a reaction path.

At the reactant geometry the twelve molecular orbitals that straddle the open shell carry no density on both atoms of the N5--O6 bond. Not one orbital of that window is a $\sigma$ or $\sigma^{*}$ orbital of the bond that is about to break. The $\sigma$(N--OH) orbital is found only by projection onto bond-directed target functions \cite{Sayfutyarova2017}, and it then appears in the occupied space with a singular value of 0.993. It lies well below the window in orbital energy. At 3.00~\AA{} the window does contain a natural orbital of the departing fragment, with a singular value of 0.997, so the relevant orbital enters the window only once the bond is nearly broken.

The consequence is that the active space changes character along the path while its index range stays fixed. The energies obtained in it are therefore not comparable from point to point, and the unpaired-electron index stays nearly constant while a bond is stretched by more than one \AA{}. In general, an orbital that is not a frontier orbital at the reactant geometry becomes one during the reaction. An index-based window cannot follow this, and a selection tied to the chemistry of the step is required.

\subsection{What the window does to the chemistry}
\label{sec:windowchem}

The same failure is visible directly in the orbitals, and it fixes the size of the advantage that a correlated initial state can give. The 12-orbital and 13-orbital windows of the tirapazamine path at 1.85~\AA{} share the same occupied orbitals and differ only in the number of virtual orbitals retained, so the comparison is clean (Table~\ref{tab:A5}).

\begin{table}[htbp]
\centering
\caption{Three active-space windows of the tirapazamine path at 1.85 \AA: the off-reference weight of the initial state, the errors of the reference and frontier circuits, and the resulting advantage. The 12-orbital and 13-orbital windows share the same occupied orbitals and are the pair compared in the text.}
\label{tab:A5}
\resizebox{\textwidth}{!}{%
\fitwidth{\begin{tabular}{lcccc}
\toprule
Window & Off-reference weight at 1.85 \AA & Reference error & Frontier error & Advantage \\
\midrule
CAS(15,10) & 0.0160 & 56.9 & 48.6 & 8.26 \\
CAS(15,12) & 0.00073 & 26.9 & 26.3 & 0.60 \\
CAS(15,13) & 0.00727 & 78.8 & 74.6 & 4.22 \\
\bottomrule
\end{tabular}}}
\par\smallskip\footnotesize Errors are in mE\textsubscript{h} against the active-space full configuration interaction energy, from 10 000 noiseless samples.
\end{table}

In the 12-orbital window the first virtual orbital, the one the circuit excites into, carries 70\% of its weight on the benzo ring and 0.2\% on the leaving hydroxyl: the pair excitation the circuit prepares is a ring excitation. In the 13-orbital window the same position is taken by an orbital with 19\% on the leaving hydroxyl and 23\% on the nitrogen it leaves from, which is the antibonding combination of the bond that breaks. The off-reference weight at that geometry rises from 0.0007 to 0.0073 and the advantage from 0.60 to 4.22~mE\textsubscript{h} with that single orbital. The window that contains the bond being broken is the one in which the frontier state has something to carry. The 10-orbital window of the same table does not contain that bond, yet it carries the largest off-reference weight of the three, at 0.0160, and the largest advantage, at 8.26~mE\textsubscript{h}. Its weight comes from a different set of excitations in a smaller virtual space. The three windows are therefore ordered by the off-reference weight of the prepared state and not by the presence of the breaking bond alone, which Section~\ref{sec:offweight} takes up. The populations of every window orbital are tabulated in Appendix~\ref{app:si}.

\subsection{The selection rule decides the correlation recovered per determinant}
\label{sec:rule}

% --- from manuscript B, section 3.8 --------------------------------------
The second active space of Section~\ref{sec:eqdim} was introduced as a control. It also allows the two selection rules to be compared directly, since both were built at the same geometries and in the same basis. The comparison favours the smaller window by a wide margin. At the four geometries the CAS(11e,12o) window of 731808 determinants lies below the CAS(15e,13o) window of 2208492 determinants by 107, 168, 133 and 129~mE\textsubscript{h}. These are total variational energies in the same atomic-orbital basis at the same geometry, and the two windows partition the orbitals into core and active differently, with 41 and 39 doubly occupied core orbitals. The difference is therefore the difference of two variational energies and not a difference of correlation energies alone. With that said, one third of the determinants place the variational energy more than 100~mE\textsubscript{h} lower.

The reason is that the two rules look for different things. Ranking the orbitals of a restricted open-shell reference by their projection onto the valence orbitals of the reacting atoms selects orbitals that are localized on the bond, whether or not they are correlated. Keeping the natural orbitals that straddle the occupation crossing of a broken-symmetry density selects orbitals by their correlation, and a broken pair appears there by construction. At the equilibrium geometry the first rule returns a window in which the aufbau determinant already has a weight of 0.996, so almost nothing is left for the method to recover.

A second consequence is practical. In the CAS(15e,13o) window on the N--OH path the aufbau state is concentrated enough that 400000 samples did not produce a product space of 8000 determinants, and that target was not reached. A window chosen without regard to correlation can therefore place the sampling problem in a regime where the subspace cannot be grown at all.

The two statements of this section and the previous one are not in conflict. A window must contain the reacting bond, which is what Section~\ref{sec:windowchem} shows, and among the windows that do, the one selected by correlation recovers more per determinant. The projection rule satisfies the first requirement and not the second.

\subsection{The off-reference weight orders the advantage within one molecule}
\label{sec:offweight}

Within one molecule the off-reference weight of the prepared state orders the advantage of the frontier initial state. We computed the noiseless SQD error for the frontier chain state and for the reference determinant at 21 points of the tirapazamine path, in three active-space windows of 10, 12 and 13 orbitals. The rank correlation between the off-reference weight and the advantage is 0.968 over all 21 points, 1.000 within the 10-orbital and 13-orbital sets taken separately, and 0.800 within the four points of the 12-orbital set. On a logarithmic scale the relation is close to a power law of exponent 0.8. The two 12-orbital geometries each appear twice in that count, once for each converged reference solution, and the two solutions give the same off-reference weight and an advantage that differs in the fifth decimal, which is a further check that the result does not depend on which solution is taken.

The practical value is that the off-reference weight is a classical quantity. It is read off the frontier state in the window, before any circuit is compiled and before any shot is spent. For a given molecule it therefore predicts which geometries and which windows are worth measuring. It does not transfer between molecules, and we make no claim that it does.

% Section 6 of the merged manuscript. 6.1 merges A's four-system table with
% B's two-path simulation, 6.2 is A's shot scaling, 6.3 is B's equal-dimension
% measurement and 6.4 is B's circuit cost. The name of 6.3 is deliberately
% distinct from that of 7.3: they are different comparisons that both A and B
% described as being "at matched subspace dimension".

\section{What the initial state is worth}
\label{sec:worth}

Two kinds of experiment appear in this section and the next, and we separate them at the outset. The Krylov results at $K \geq 2$ below are classical simulations of the sampling, evaluated on exact state vectors. Every run on a quantum device in this work is sample-based quantum diagonalization at $K = 1$, that is, sampling from the prepared state alone with no time evolution. The reason is the circuit cost of a single Krylov vector, which Section~\ref{sec:cost} gives as $4.7 \times 10^{5}$ two-qubit gates in the first-order Trotter scheme used there. No hardware demonstration of the Krylov extension is reported here, and the simulated and measured results below should not be read as one experiment.

\subsection{Noiseless SKQD with the two initial states}
\label{sec:noiseless}

The frontier initial state lowers the SQD error at $K = 1$ in every system studied, and the advantage disappears by $K = 4$. The size of the advantage follows the gain in weight on the exact ground state, not the size of the active space. Errors are given against the exact CASCI energy of the same window, with 1000 shots per Krylov state and the median of five seeds, as Hartree--Fock over frontier (Table~\ref{tab:A3}).

\begin{table}[htbp]
\footnotesize
\centering
\caption{Noiseless sample-based Krylov diagonalization with Hartree-Fock and frontier initial states, at Krylov dimensions K = 1, 2, 4 and 8.}
\label{tab:A3}
\resizebox{\textwidth}{!}{%
\fitwidth{\begin{tabular}{lccccccc}
\toprule
System & Window & Determinants & Overlap HF / frontier & K = 1 & K = 2 & K = 4 & K = 8 \\
\midrule
TPZH radical, equilibrium & (15e,10o) & 5 400 & 0.938 / 0.966 & 49.1 / 39.7 & 19.6 / 13.9 & 4.3 / 3.6 & 1.3 / 1.1 \\
SR4317 + $\cdot$OH & (15e,10o) & 5 400 & 0.923 / 0.944 & 54.1 / 42.8 & 32.8 / 33.9 & 4.0 / 3.0 & 0.1 / 0.5 \\
Quinizarin core, neutral & (10e,10o) & 63 504 & 0.861 / 0.870 & 80.4 / 75.1 & 54.4 / 52.5 & 9.4 / 10.3 & 2.8 / 2.9 \\
Semiquinone anion & (9e,9o) & 15 876 & 0.865 / 0.881 & 69.3 / 65.5 & 39.9 / 40.0 & 6.9 / 6.8 & 1.5 / 1.5 \\
\bottomrule
\end{tabular}}}
\end{table}

The advantage at $K = 1$, defined as the Hartree--Fock error minus the frontier error, is 9.4 and 11.3~mE\textsubscript{h} for the two TPZ geometries and 5.3 and 3.8~mE\textsubscript{h} for the two quinone species. The weight of the frontier state exceeds that of the Hartree--Fock determinant by 0.028 and 0.021 in the TPZ cases, and by 0.009 and 0.016 in the quinone cases. The ordering of the advantages follows the ordering of the gains in weight.

At $K = 2$ the advantage is already irregular, with values between $-1.1$ and $+5.7$~mE\textsubscript{h}. At $K = 4$ and $K = 8$ the two initial states agree to within 1~mE\textsubscript{h} in all four systems. Once the Krylov space supplies the missing configurations, the choice of initial state no longer matters.

The two rows of Table~\ref{tab:A3} that belong to tirapazamine are the two ends of one scan: the equilibrium geometry of the TPZH radical and the separated products of the N--OH release of Section~\ref{sec:noh}, which are SR4317 and a hydroxyl radical.

\paragraph{Window size.} The absolute error is set by the dimension of the window, not by the initial state. In the larger CAS(15e,13o) window of TPZ, which spans 2.2 million determinants, the $K = 8$ error is 7.4 to 11.0~mE\textsubscript{h}, against 0.1 to 1.3~mE\textsubscript{h} in the 5400-determinant window. The quinone windows, at 15876 and 63504 determinants, give $K = 8$ errors of 1.5 and 2.8~mE\textsubscript{h}. For a fixed sampling budget the error grows with the size of the space to be covered.

\paragraph{Along a reaction path.} In the CAS(15e,13o) window the advantage at $K = 1$ and $K = 4$ is largest where the weight is lowest. At the equilibrium geometry the two weights are 0.931 and 0.934 and the advantage is below 1~mE\textsubscript{h}; at the barrier they are 0.856 and 0.887 and the advantage is 5.3~mE\textsubscript{h} at $K = 1$ and 7.6~mE\textsubscript{h} at $K = 4$. The frontier state helps where the Hartree--Fock determinant is a poor starting point, which is where a static-correlation problem is hardest.

The two paths of Section~\ref{sec:paths} show the same dependence in a setting where the chemistry is controlled rather than varied across species.

% --- from manuscript B, section 3.6 --------------------------------------
\subsection{The two paths in simulated SKQD}
\label{sec:skqd}

\begin{figure}[htbp]
\centering
\includegraphics[width=\textwidth]{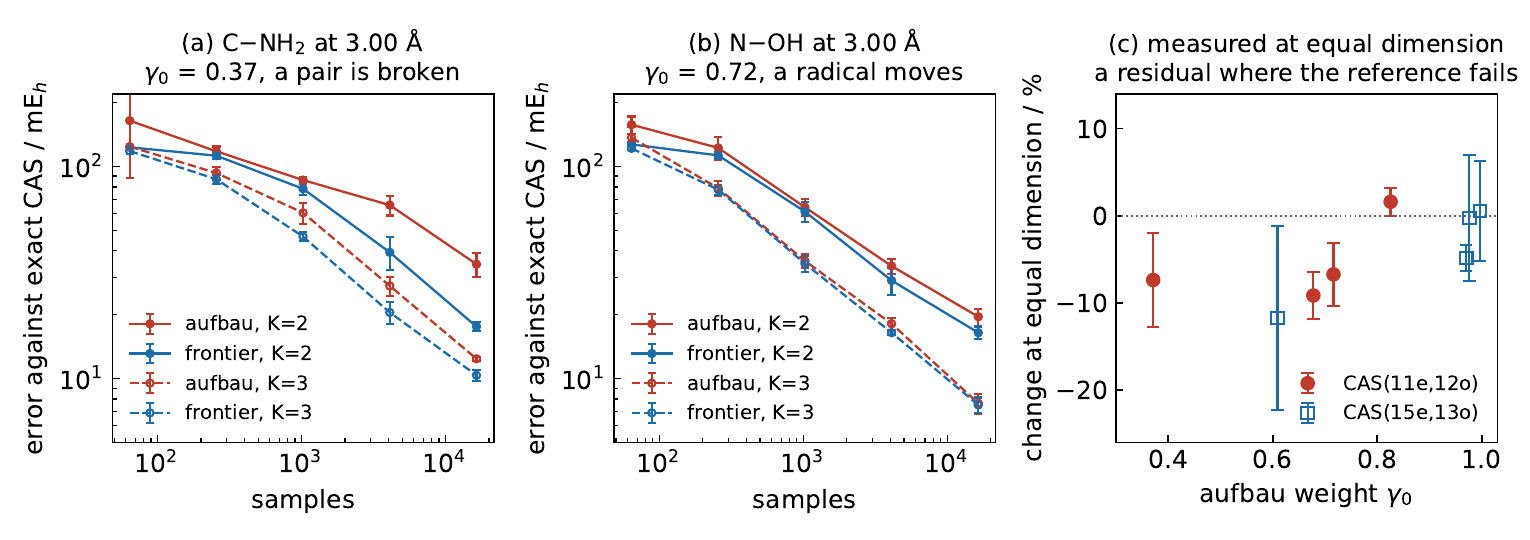}
\caption{Simulated SKQD. (a) At the geometry where an electron pair is broken, the two initial states separate at every sample count. (b) Where only a radical moves, the curves nearly coincide. (c) The measured comparison at equal subspace dimension: the dimension-adjusted change on going from the aufbau determinant to the frontier initial state, against the aufbau weight, for the four geometries of each of the two active spaces of Section~\ref{sec:eqdim}. Points below the dotted line favour the frontier state. Error bars in (a) and (b) are the spread of five seeds, and in (c) the spread over the two target dimensions and two Krylov dimensions.}
\label{fig:sqd}
\end{figure}

Figure~\ref{fig:sqd} and Table~\ref{tab:sqd} report the energy error of the sampling protocol of (1) against the exact CAS(11e,12o) energy.

At Krylov dimension $K = 1$ the subspace built from the aufbau determinant has dimension one. Sampling a single determinant returns that determinant, so the error stays at 318.8~mE\textsubscript{h} however many samples are drawn. The frontier state gives a subspace of dimension twenty under the same conditions and an error of 119.1~mE\textsubscript{h}. We stress that the $K = 1$ comparison carries no quantum content. The support of the frontier state is the determinant set of a four-orbital complete active space, which is enumerated classically at negligible cost. The $K = 1$ row is therefore a classical baseline, and it is reported here to show where the sampled subspace begins rather than as evidence of any advantage from the device.

At 3.00~\AA{} on the C--NH\textsubscript{2} path the frontier state at $K = 2$ reaches 17.6~mE\textsubscript{h}, which the aufbau determinant reaches only at $K = 3$. The same accuracy is therefore obtained with one Krylov vector fewer. A saved Krylov vector removes one round of time evolution, while the frontier state is more expensive to prepare than a single determinant. The two costs are weighed against each other in Section~\ref{sec:cost}. The comparison at equal subspace dimension, which removes the classical diagonalization cost, is given in Section~\ref{sec:eqdim}.

The size of the benefit follows the aufbau weight. At $K = 2$ with 16384 samples the error falls by 49\% at a weight of 0.371, by 33\% at 0.678, by 16\% at 0.716 and by 13\% at 0.826.

\subsection{Shot scaling on hardware at $K = 1$}
\label{sec:shots}

The advantage of the frontier initial state is a reduction of the sampling cost, not a fixed improvement in accuracy. In order to establish this we repeated two systems on ibm\_cleveland at $K = 1$ and 10000, 40000 and 160000 shots, with the frontier circuit and the gate-matched reference control at each budget (Table~\ref{tab:A6}).

\begin{table}[htbp]
\centering
\caption{Errors of the frontier and reference circuits on ibm\_cleveland at 10 000, 40 000 and 160 000 shots, for two systems.}
\label{tab:A6}
\fitwidth{\begin{tabular}{lcccc}
\toprule
System & Circuit & 10 000 & 40 000 & 160 000 \\
\midrule
TPZ separated, CAS(15,12) & frontier & 36.37 & 26.07 & 18.07 \\
TPZ separated, CAS(15,12) & reference & 45.33 & 40.98 & 28.57 \\
Quinizarin core, CAS(10,10) & frontier & 57.18 & 46.59 & 17.33 \\
Quinizarin core, CAS(10,10) & reference & 77.84 & 49.92 & 21.39 \\
\bottomrule
\end{tabular}}
\par\smallskip\footnotesize Errors in mE\textsubscript{h}, median over three recovery seeds.
\end{table}

Both circuits improve with the budget, and they converge toward each other. This is the behaviour the sampling bound of Appendix~\ref{app:bound} predicts. The budget is set by the least probable essential configuration, and once the shot count is large enough that replacement noise has populated the essential set from either seed, the two runs are sampling the same subspace.

The useful way to read the table is in units of shots rather than of energy: at what budget does the reference control reach the error the frontier circuit already has. Three budgets do not determine the functional form, so the answer requires an interpolation, and we state it. The error of the reference control is taken to vary linearly in the logarithm of the shot number between the two measured budgets that bracket the target error; the target error is the frontier error measured at the budget in question. Under that model the saving is a factor of 6.7 on the tirapazamine path at 10000 shots and 2.8 on the quinone core at the same budget. Taking the error to vary linearly in the shot number instead gives 8.5 and 3.2, so the model choice moves the factor by about a quarter. At 40000 shots on the quinone core the same construction gives 1.2, that is almost no saving.

Two statements survive the interpolation. The saving is largest at the lowest budget and falls as the budget grows, on both systems. And it is larger on the tirapazamine path, whose window holds 392040 determinants, than on the quinone core, whose window holds 63504. Neither the functional form nor a single representative factor is established by three budgets on two systems.

The recovered subspace dimensions show the mechanism directly. For the frontier circuit they are 100, 276 and 726 on the tirapazamine path, against 36, 112 and 510 for the control. On the quinizarin core they are 121, 324 and 729 against 16, 256 and 625. The reference seed starts from a subspace of 16 configurations and needs four times the shots to reach the size the frontier seed reaches immediately. This is the same mechanism that Section~\ref{sec:eqdim} measures in the noiseless simulation, seen here on a device.

For the systems of this work the saving is therefore largest in the shot-starved regime, which is where present hardware operates. A demonstration run at a budget large enough to saturate the subspace will not show the effect, and reporting a single error at a single budget does not establish it either way.

% --- from manuscript B, sections 3.7 and 3.9 -----------------------------
\subsection{The initial state at equal subspace dimension}
\label{sec:eqdim}

The comparison above holds the number of samples fixed. Samples are the costly resource on a device, so this is the comparison that a measurement budget imposes. It is not, however, the comparison that isolates the quality of the sampled subspace, because the two initial states do not produce subspaces of the same size from the same number of samples. Table~\ref{tab:sqd} gives the dimensions. At 3.00~\AA{} on the C--NH\textsubscript{2} path the frontier state reaches a product space of 8644 determinants where the aufbau determinant reaches 4402.

We therefore repeated the comparison at equal subspace dimension, which is the quantity that sets the classical diagonalization cost. The comparison is made by target-dimension sampling with a local dimension correction, rather than by interpolating between runs at different Krylov depths. We fix a target dimension, grow the number of samples until the product space first reaches it, and evaluate the Ritz energy at that point. The sampled dimension advances in steps, so the two initial states overshoot the target by different amounts. We therefore fit the local power law of the error against the dimension from the two targets of each initial state, with exponents between $-0.59$ and $-0.75$, and bring the frontier error to the dimension that the aufbau run reached. The adjustment spans a few percent of dimension and not a change of Krylov depth.

Most of the advantage disappears, and a small part of it does not. The result is given in Table~\ref{tab:eqdim}. Where the aufbau determinant is degraded the error at equal dimension is lower by $7.75 \pm 1.26\%$, pooling the twelve rows of the three geometries with a weight below 0.74. The interval is the standard error of those twelve rows about their mean. They are not twelve independent chemical systems: they are three geometries, each measured at two target dimensions and two Krylov dimensions, with five seeds averaged within each row, so the quoted interval describes the spread across targets, depths and geometries and not a population of systems. Where it is intact, at a weight of 0.826, the change is $+1.61 \pm 0.92\%$ and is not distinguishable from zero. The residual therefore follows the weight, which the interpolated comparison did not resolve.

We repeated the measurement in a second active space in order to test whether the residual belongs to the selection rule. The second window keeps seven doubly occupied orbitals, the singly occupied orbital and five virtual orbitals of a restricted open-shell reference, ranked by their projection onto the minimal-basis valence orbitals of the reacting atoms, which gives CAS(15e,13o) and 2208492 determinants. At the same geometry and in the same basis the two windows share only three to five of their twelve and thirteen directions, with the remainder at principal angles of $66^{\circ}$ or more and all but one above $79^{\circ}$, so they are largely different spaces. The residual survives the change. Intervals quoted here are standard errors of the mean. In the second window the residual is $-11.75 \pm 6.08\%$ at the broken-pair geometry and $-0.86 \pm 2.07\%$ where the aufbau determinant is intact. Pooling both windows gives $-8.75 \pm 1.71\%$ over sixteen degraded rows and $-0.16 \pm 1.51\%$ over fourteen intact rows.

This identifies the mechanism and divides it. The ratio of the two subspace dimensions at equal samples is 1.96, 1.35, 1.13 and 1.13 at weights of 0.371, 0.678, 0.716 and 0.826. That ratio is predicted by the weight with $R^2 = 0.958$, and the error reduction at equal samples is in turn predicted by the ratio with $R^2 = 0.911$. At an overlap of 0.371 the error ratio at equal samples is 0.510 and at equal dimension it is 0.926, so the part that comes from the size of the subspace alone is 0.551, a reduction of 45\%. On a logarithmic scale the size accounts for 89\% of the gain and the quality of the subspace for 11\%. A correlated initial state therefore has support on more determinants, and it also samples a slightly better subspace of a given size, but the first effect is the larger by almost an order of magnitude. The ratio 89 to 11 is a decomposition of this one geometry, where the error ratios happen to be 0.510 and 0.926; it is not a constant of the method, and at the geometries where the aufbau determinant is intact there is no gain to divide.

The practical consequence depends on which resource binds. Where shots are the limiting cost, as on hardware, the frontier initial state converts a fixed measurement budget into a larger subspace and a lower energy. Where the classical diagonalization limits the calculation, the remaining advantage is a few percent of the error, which is unlikely to repay the cost of preparing the state.

\begin{table}[htbp]
\centering
\caption{Error of simulated SKQD against the exact CAS(11e,12o) energy, at Krylov dimension two with 16384 samples. Errors in mE\textsubscript{h}. The last two columns give the dimension of the product space that the samples span.}
\label{tab:sqd}
\fitwidth{\begin{tabular}{lcccccccc}
\toprule
& & weight & \multicolumn{2}{c}{error} & & \multicolumn{2}{c}{subspace dimension} \\
\cmidrule(lr){4-5}\cmidrule(lr){7-8}
bond & $r$ / \AA & aufbau $\gamma_0$ & aufbau & frontier & reduction & aufbau & frontier \\
\midrule
C--NH\textsubscript{2} & 3.00 & 0.371 & 34.6 & 17.6 & 49\% & 4402 & 8644 \\
C--NH\textsubscript{2} & 2.20 & 0.678 & 25.3 & 16.9 & 33\% & 3515 & 4730 \\
N--OH & 3.00 & 0.716 & 19.5 & 16.4 & 16\% & 4127 & 4671 \\
C--NH\textsubscript{2} & 1.35 & 0.826 & 11.7 & 10.2 & 13\% & 2798 & 3162 \\
\bottomrule
\end{tabular}}
\end{table}

\begin{table}[htbp]
\centering
\caption{Change in the simulated SKQD error on going from the aufbau determinant to the frontier initial state, at equal subspace dimension. The sample count is grown until the product space first reaches a target dimension of 2500 or 8000, and the frontier error is brought to the dimension the aufbau run reached by the local power law fitted from that state's own two targets. Each entry is the mean over the targets and over Krylov dimensions two and three, with five seeds each; $n$ is the number of rows averaged. A negative entry favours the frontier state.}
\label{tab:eqdim}
\fitwidth{\begin{tabular}{llcccc}
\toprule
window & bond, $r$ / \AA & aufbau $\gamma_0$ & change & s.d. & $n$ \\
\midrule
CAS(11e,12o) & C--NH\textsubscript{2}, 3.00 & 0.371 & $-7.4\%$ & 5.4 & 4 \\
             & C--NH\textsubscript{2}, 2.20 & 0.678 & $-9.2\%$ & 2.7 & 4 \\
             & N--OH, 3.00 & 0.716 & $-6.7\%$ & 3.6 & 4 \\
             & C--NH\textsubscript{2}, 1.35 & 0.826 & $+1.6\%$ & 1.6 & 4 \\
\midrule
CAS(15e,13o) & C--NH\textsubscript{2}, 3.00 & 0.609 & $-11.8\%$ & 10.5 & 4 \\
             & N--OH, 3.00 & 0.970 & $-4.9\%$ & 1.5 & 2 \\
             & C--NH\textsubscript{2}, 2.20 & 0.976 & $-0.3\%$ & 7.3 & 4 \\
             & C--NH\textsubscript{2}, 1.35 & 0.996 & $+0.5\%$ & 5.7 & 4 \\
\bottomrule
\end{tabular}}
\end{table}

\subsection{Circuit cost of a Krylov vector against the cost of the initial state}
\label{sec:cost}

The arguments above are about counts of samples and of Krylov vectors. In order to say what they are worth on a device we compiled the corresponding circuits. The active space maps to 24 qubits under the Jordan--Wigner transformation. The qubit Hamiltonian has 29729 Pauli terms with a mean weight of 8.93 and a maximum weight of 24. A first-order Trotter step of this Hamiltonian therefore requires at least $4.7 \times 10^{5}$ two-qubit gates, counting $2(w-1)$ for a term of weight $w$ and before any routing overhead is added.

The two initial states were compiled for a heavy-hex coupling map of 133 qubits. The aufbau determinant needs eleven single-qubit gates and no two-qubit gate. The frontier state has 24 nonzero amplitudes on eight qubits, and the standard state-preparation routine compiles it to 592 two-qubit gates at depth 2139. A circuit written for this particular state would be cheaper, so 592 is an upper bound.

The comparison is therefore decided by a factor of about 800. Preparing the correlated initial state costs at most 592 two-qubit gates, and the Krylov vector that it saves costs $4.7 \times 10^{5}$ in the same first-order Trotter scheme. Both numbers belong to one pair of implementations, and a different compilation of either would move them. They are estimates for those implementations and not a hardware measurement of a Krylov step, and no Krylov vector was prepared on a device in this work. The ratio is quoted to show that the preparation cost is small against the step it replaces in this scheme, not to bound either cost over all methods of Hamiltonian simulation.

The absolute numbers carry a second message. At this active-space size one Krylov vector is already far beyond what present devices can execute, whatever initial state is used. The resource argument above is therefore about the structure of the algorithm and not about a calculation that could be run today. Reducing the Hamiltonian simulation cost, rather than improving the initial state, is what stands between this protocol and hardware at this size.

% Section 7 of the merged manuscript, carried whole from manuscript A. The
% one substantive change is the name of 7.3: A and B both described a
% comparison as being "at matched subspace dimension", and the two are
% different experiments. The numerical corrections of A_corrections.md are
% applied here.

\section{What a device returns}

Every run reported in this section is sample-based quantum diagonalization at $K = 1$, as stated in Section~\ref{sec:worth}.

\subsection{Hardware SQD on a trapped-ion and a superconducting device}
\label{sec:twodevices}

In the 13-orbital window at 10000 shots the advantage of the frontier initial state survives on the trapped-ion device and is masked on the superconducting device. The masking is caused by configuration recovery acting on noise-generated bitstrings, not by a failure of the initial state. The masking is specific to this regime: Section~\ref{sec:gatematched} reports seven systems in smaller windows where the frontier circuit gives the lower error on both devices, and the shot-scaling experiment of Section~\ref{sec:shots} shows how the two regimes connect.

\begin{figure}[htbp]
\centering
\includegraphics[width=0.85\textwidth]{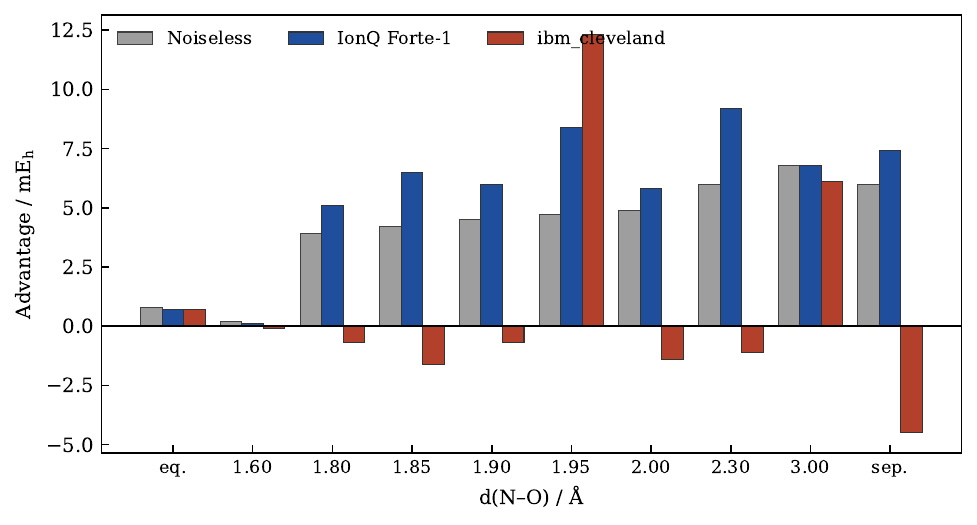}
\caption{Advantage of the frontier initial state on hardware at $K = 1$, defined as the Hartree--Fock control error minus the frontier error, in mE\textsubscript{h}, for the ten geometries of the TPZ path in the CAS(15e,13o) window on 26 qubits. Shots are 10000 per IBM circuit and 2000 per IonQ circuit. The IonQ bars follow the noiseless bars geometry by geometry; the IBM bars do not.}
\label{fig:hwadv}
\end{figure}

The advantage along the path is plotted in Figure~\ref{fig:hwadv}. On IonQ Forte-1 the frontier state gives the lower error at all ten geometries. The advantage per geometry correlates with the noiseless advantage, with a Pearson coefficient of 0.92. The advantage is below 1~mE\textsubscript{h} near equilibrium and rises to 5 to 9~mE\textsubscript{h} along the dissociation coordinate, which is the trend of the noiseless calculation.

On ibm\_cleveland the frontier state gives the lower error at only three of ten geometries, and the advantage scatters between $-4.5$ and $+12.3$~mE\textsubscript{h}. The absolute errors on that device are also lower than the noiseless errors, by 5 to 13~mE\textsubscript{h} in the barrier region, for both circuits alike.

The cause is visible in the raw counts. Each IonQ circuit returns 21 to 51 distinct bitstrings, and the IonQ control circuit reproduces the noiseless Hartree--Fock error to within 0.1~mE\textsubscript{h} at every geometry. Each ibm\_cleveland circuit returns 113 to 125 distinct bitstrings. On the superconducting device the noise therefore supplies additional configurations, and configuration recovery converts them into an enlarged subspace that lowers the error whatever the initial state was. On the trapped-ion device the noise supplies few extra configurations, so the subspace is set by the prepared state.

The frontier circuits on IonQ give errors 1.4 to 2.4~mE\textsubscript{h} below the noiseless frontier values, so a small amount of noise is mildly beneficial there as well. The fraction of bitstrings with the correct electron numbers is 87\% for the frontier circuit and 93 to 94\% for the control circuit on IonQ; on ibm\_cleveland the two fractions are 86.8 to 87.7\% and 85.0 to 86.1\%. The IonQ difference is not explained by the compiled gate count, because the control circuit of this experiment carries the larger number of two-qubit gates. We report it as an observation and do not assign a cause.

The result of this section and those of the next two are not in conflict, and the variable that separates them is how much of the determinant space the shot budget can reach. The CAS(15e,13o) window holds 2208492 determinants, and 10000 shots recover a subspace of order one hundred, so the sampled subspace is set almost entirely by which configurations the noise happens to supply. The windows of the next section hold 15876 to 392040 determinants, where the same budget recovers a comparable number of configurations out of a far smaller space, and the prepared state still determines which ones they are. The shot-scaling experiment makes this a controlled statement rather than an inference across systems: raising the budget on the quinone core from 10000 to 40000 shots reduces the advantage from 20.7 to 3.3~mE\textsubscript{h}, because the reference control reaches the same subspace size once it is given enough shots.

An initial-state comparison therefore has three conditions to meet before a null result means anything. The window must leave off-reference weight for the state to carry, the control must be matched in two-qubit gate count, and the shot budget must not be large enough relative to the determinant space to saturate the subspace from either seed. All three are checked classically before the measurement. The fourth condition, a classical baseline at the dimension each run reaches, is the subject of Section~\ref{sec:classical}.

\subsection{Hardware SQD for both drugs with gate-matched controls}
\label{sec:gatematched}

We measured seven systems on two devices with controls matched in two-qubit gate count (Table~\ref{tab:A4}). The systems are the tirapazamine path at two geometries in a 12-orbital window, the doxorubicin quinone core in its neutral and semiquinone forms, and the semiquinone--oxygen complex at three approach distances. Each circuit was run with 2000 shots on IonQ Forte-1 and 10000 shots on ibm\_cleveland. The brackets in the table are the 16th and 84th percentiles of 12 multinomial resamples of each circuit's own measured counts. They are marginal intervals of one energy and are not the test of whether a gain is resolved; that test is the paired resampling of the difference reported below.

\begin{table}[htbp]
\centering
\footnotesize
\centering
\caption{Measured errors of the frontier and gate-matched control circuits on IonQ Forte-1 and ibm\_cleveland for the seven systems, with the gain of the frontier state over its control.}
\label{tab:A4}
\resizebox{\textwidth}{!}{%
\fitwidth{\begin{tabular}{lccccccc}
\toprule
System & Qubits & IonQ frontier & IonQ control & IonQ gain & IBM frontier & IBM control & IBM gain \\
\midrule
TPZ 1.85 \AA & 24 & 26.34 [26.21, 26.34] & 26.94 & +0.60 & 26.03 [25.78, 26.10] & 26.92 & +0.89 \\
TPZ separated & 24 & 41.38 [41.33, 41.86] & 45.72 & +4.35 & 41.31 [39.90, 42.09] & 45.52 & +4.21 \\
Quinizarin core, neutral & 20 & 76.41 [75.40, 77.15] & 80.41 & +4.00 & 63.01 [61.53, 64.67] & 79.11 & +16.09 \\
Semiquinone & 18 & 68.40 [68.14, 68.40] & 69.29 & +0.89 & 67.00 [66.88, 67.93] & 69.29 & +2.28 \\
Semiquinone + O\textsubscript{2}, 2.8 \AA & 22 & 141.06 & 142.01 & +0.95 & 140.15 [139.35, 140.59] & 141.48 & +1.33 \\
Semiquinone + O\textsubscript{2}, 3.6 \AA & 22 & 141.03 & 141.71 & +0.67 & 140.96 [140.92, 140.97] & 141.88 & +0.91 \\
Semiquinone + O\textsubscript{2}, 9.0 \AA & 22 & 140.91 & 141.80 & +0.89 & 140.80 [140.56, 140.91] & 141.59 & +0.79 \\
\bottomrule
\end{tabular}}}
\end{table}

The frontier initial state gives the lower error in all seven systems on both devices, and the gains range from 0.6 to 16.1~mE\textsubscript{h}.

Whether a gain is resolved is a question about the difference of two energies, so we resampled the difference directly rather than comparing two separate intervals. Each of 200 resampling units draws new counts for both circuits from their own measured multinomials at the measured shot number, solves both with the same configuration-recovery seed, and returns the gain of that unit as the control energy minus the frontier energy. Thirteen of the fourteen system--device pairs give a gain whose 95\% interval excludes zero and which is positive in every unit but one. The exception is the oxygen complex at 3.6~\AA{} on ibm\_cleveland, where the gain has a median of 0.84~mE\textsubscript{h}, a 95\% interval of $-0.14$ to 1.12~mE\textsubscript{h}, and a positive value in 74\% of the units. We do not count that pair as resolved. Drawing the recovery seed afresh in each unit, so that shot noise and seed choice vary together, changes no conclusion: the same thirteen pairs are resolved and the same one is not.

The recovery seed alone, with the counts held at their measured values, moves the gain by a standard deviation of zero to 2.0~mE\textsubscript{h} across the fourteen pairs. It is zero for the trapped-ion runs in which the control returns a single bitstring, and largest for the two superconducting runs with the largest gains. The sign of a gain is therefore better determined than its size, and the sizes quoted above should be read as the values measured at the stated shot budget rather than as converged quantities. The per-pair quantiles are in Appendix~\ref{app:si}.

The control circuits establish that the comparison measures the initial state. On IonQ Forte-1 the reference control reproduces the noiseless Hartree--Fock error to every digit reported in six of the seven systems, at 26.94, 45.72, 80.41, 69.29, 142.01 and 141.80~mE\textsubscript{h}, and its recovered subspace has dimension one in four of them. The exception is the oxygen complex at 3.6~\AA, where the control recovers three configurations and returns 141.71~mE\textsubscript{h} against a noiseless value of 141.94, so a trapped-ion control is not guaranteed to return the reference energy alone. The identity control, which carries no two-qubit gate at all, was measured for the two tirapazamine systems. It returns a single bitstring in both. On IonQ Forte-1 it gives the same energy as the gate-matched control. On ibm\_cleveland it agrees at 1.85~\AA{} and returns 45.72~mE\textsubscript{h} at the separated geometry against 45.52 for the gate-matched control, a difference of 0.20~mE\textsubscript{h}. On a trapped-ion device, therefore, replacement noise acting on a single reference determinant supplies nothing that configuration recovery can use. For the oxygen complexes the frontier circuit on that device also reproduces its own noiseless value to the digits reported, at 141.06, 141.03 and 140.91~mE\textsubscript{h}, because a circuit with two two-qubit gates loses too few shots to generate new configurations.

On ibm\_cleveland the frontier circuit falls below its own noiseless value in all seven systems while the control does not. This is the asymmetry anticipated in Appendix~\ref{app:noise}, in which replacement noise enlarges the sampled subspace when it acts on a seed that already overlaps the correlating determinants. The recovered subspace dimensions make the mechanism explicit, at 48 to 121 for the frontier circuits against 2 to 36 for the controls.

A device-dependent difference in the size of the gain is established for one system only. With resampling intervals, the gains on the two devices agree for the tirapazamine path, at 4.21 against 4.35~mE\textsubscript{h} at separation, and for the oxygen complexes. They differ clearly for the neutral quinone core, at 16.09 on the superconducting device against 4.00 on the trapped-ion device. The seven systems are too few to decide whether that reflects the smaller determinant space of the quinone window or a property of the devices, and we do not generalize from it.

\subsection{The sampled subspace against classical selection at the same dimension}
\label{sec:classical}

This section and Section~\ref{sec:eqdim} both compare energies at a common subspace dimension, and they are different experiments. Section~\ref{sec:eqdim} holds the method fixed and varies the initial state. This section holds the sampling fixed and asks what a classical method would do with a subspace of the same size.

A sampled subspace of dimension $d$ must be judged against what dimension $d$ can do. We therefore computed two classical baselines at the dimension each hardware run actually reached (Table~\ref{tab:A7}). The first is a selected configuration interaction, with its cutoff tuned to that dimension. The second is a top-weight benchmark, obtained by diagonalizing in the $d$ determinants that carry the largest weight in the exact solution. It is a natural reference point because it uses the exact solution to choose the determinants, and it is therefore not available in a calculation. We make no optimality claim for it: a subspace of dimension $d$ chosen without the determinant restriction can be more accurate, and even among determinant subspaces the top-weight choice is not guaranteed to minimize the Ritz energy.

\begin{table}[htbp]
\centering
\caption{Classical baselines at the subspace dimension each hardware run reached: the sampled subspace, a selected configuration interaction with its cutoff tuned to that dimension, and the top-weight benchmark.}
\label{tab:A7}
\fitwidth{\begin{tabular}{lcccc}
\toprule
System & Dimension & SQD & Selected CI & Top-weight \\
\midrule
TPZ 1.85 \AA, CAS(15,12) & 48 & 25.61 & 17.52 & 10.40 \\
TPZ separated, CAS(15,12) & 100 & 36.37 & 22.99 & 12.14 \\
Quinizarin core, CAS(10,10) & 121 & 57.18 & 53.40 & 18.69 \\
Semiquinone, CAS(9,9) & 12 & 66.86 & 62.63 & 53.50 \\
Semiquinone + O\textsubscript{2}, 2.8 \AA & 18 & 139.26 & 132.51 & 63.53 \\
Semiquinone + O\textsubscript{2}, 3.6 \AA & 20 & 140.78 & 132.38 & 58.44 \\
Semiquinone + O\textsubscript{2}, 9.0 \AA & 7 & 140.56 & 138.19 & 64.34 \\
\bottomrule
\end{tabular}}
\par\smallskip\footnotesize Errors in mE\textsubscript{h} for the ibm\_cleveland frontier circuits; the selected-CI cutoff is tuned to within a few configurations of the measured dimension.
\end{table}

Two conclusions follow, and we state the unfavourable one first. At matched dimension the classical selection is more accurate than the sampled subspace in every row of the table, by 2 to 13~mE\textsubscript{h}. The rows are the ibm\_cleveland frontier circuits; the trapped-ion runs are treated separately below, because the dimensions they reach are too small for the classical cutoff to resolve. Both methods remain far above the top-weight benchmark, by 7 to 82~mE\textsubscript{h}, so in neither case do the configurations found carry the weight that the same number of exactly chosen determinants would. The present calculations therefore do not demonstrate a quantum advantage, and we do not claim one. The active spaces are classically tractable by construction, since the reference energies are exact diagonalizations of spaces of 63504 to 2208492 determinants.

The one regime where the sampled subspace wins is where the classical cutoff cannot resolve the problem. At dimensions of two and three, which is what the IonQ circuits reach for the oxygen complexes, the selected-CI iteration collapses onto the reference determinant and returns its energy, while the two or three determinants the sampler returns include a correlating configuration. Writing the sampled subspace first and the selected configuration interaction at the same dimension second, the errors are 141.06 against 142.01~mE\textsubscript{h} at 2.8~\AA, 141.03 against 141.93 at 3.6~\AA, and 140.91 against 141.79 at separation. The second number of each pair is the energy of the reference determinant and not the measured control of Table~\ref{tab:A4}, although at 2.8~\AA{} the two coincide to the digits reported. The margins are below one mE\textsubscript{h} and we do not read them as more than an existence statement.

\subsection{Relative energies along the path}
\label{sec:relative}

An absolute error of tens of mE\textsubscript{h} is tolerable if it cancels in the energy differences that carry the chemistry. We therefore evaluated the error in the relative energies of the tirapazamine path, taking the free radical as the reference. For a point $R$ and the reference $R_0$ the quantity tabulated is
\begin{equation}
\Delta(R) = \left[ E_{\mathrm{SQD}}(R) - E_{\mathrm{SQD}}(R_0) \right] - \left[ E_{\mathrm{FCI}}(R) - E_{\mathrm{FCI}}(R_0) \right],
\label{eq:delta}
\end{equation}
where $E_{\mathrm{FCI}}$ is the exact energy of the active space at that geometry. The values are signed, and every one of them is positive (Table~\ref{tab:A8}). The errors do not cancel.

\begin{table}[htbp]
\centering
\caption{Relative energies along the dissociation path and their signed errors against the exact energy of the active space at each geometry.}
\label{tab:A8}
\fitwidth{\begin{tabular}{lcccc}
\toprule
Point & Exact $\Delta E$ & Error, noiseless & Error, IonQ & Error, IBM \\
\midrule
1.60 \AA & 3.01 & 3.38 & 3.38 & 4.57 \\
1.80 \AA & 17.05 & 11.70 & 10.87 & 9.51 \\
1.85 \AA & 9.23 & 13.51 & 11.93 & 10.09 \\
1.90 \AA & 4.48 & 12.96 & 11.94 & 9.67 \\
1.95 \AA & 0.33 & 12.56 & 10.17 & 4.02 \\
2.00 \AA & $-$3.37 & 12.43 & 11.78 & 7.29 \\
2.30 \AA & $-$16.21 & 12.80 & 10.74 & 8.15 \\
3.00 \AA & $-$24.30 & 13.39 & 13.31 & 8.91 \\
separated & $-$19.46 & 13.27 & 12.28 & 12.36 \\
\bottomrule
\end{tabular}}
\par\smallskip\footnotesize All values in kcal/mol. The exact column is the active-space full configuration interaction energy difference; the other three columns are the signed errors of that difference.
\end{table}

The mean absolute error of the relative energies is 11.8~kcal/mol for the noiseless frontier state, 10.7 on IonQ Forte-1 and 8.3 on ibm\_cleveland, with maxima of 13.5, 13.3 and 12.4. At 1.85~\AA{} the exact relative energy of this column is 9.2~kcal/mol while the error is 10.1 to 13.5~kcal/mol, so at that one geometry the error exceeds the quantity itself. The largest exact relative energy of the column is 17.1~kcal/mol at 1.80~\AA, and the errors there are 9.5 to 11.7~kcal/mol. The reason is visible in the absolute errors. They are 53.0 and 58.4~mE\textsubscript{h} at the two bound geometries and 71.7 to 74.6~mE\textsubscript{h} at the eight geometries from 1.80~\AA{} outward, so they do not grow smoothly along the coordinate but step up by about 15~mE\textsubscript{h} once the hydroxyl begins to leave and stay flat thereafter. The reference of the differences is one of the two bound geometries, so every difference inherits that step, which is why all nine values of \eqref{eq:delta} have the same sign and why the spread among them is small compared with their magnitude.

This sets the standing of the hardware results in this work. They establish how an initial state, a control and a classical baseline should be constructed and compared, and they do so against an exact reference. They do not yet resolve the energy differences that decide the chemistry. The barrier of 15.5 to 16.2~kcal/mol of Section~\ref{sec:noh}, the one-electron reduction energy and the back-oxidation profile come from the classical multireference calculations, and nothing in this work reproduces them from sampled subspaces at the budgets used here. Closing that gap is a question of sampling efficiency and active-space size rather than of device error alone.

Our negative result is specific to these active spaces and does not contradict the reported cases in which a sampled subspace is the more accurate of the two. Kirby and co-workers constructed Hamiltonians with sparse ground states for which representative classical heuristics fail, and showed that sample-based Krylov quantum diagonalization outperforms standard selected configuration interaction on a 49-qubit instance of that construction \cite{Kirby2026}. They note that their problem remains solvable classically by iterative solvers written for that construction. The two findings bound the question from opposite sides. A drug active space built from frontier orbitals of a reduction site is not a sparse-ground-state instance, and for such spaces the classical selection remains ahead at matched dimension.

The difference that does not appear in the table is cost. A selected-CI iteration screens candidate excitations against the full determinant space, so its work grows with that space. The sampler and the subsequent reduced diagonalization grow with the number of distinct configurations observed. For the spaces studied here the first cost is small, and we measured it rather than argued it. On two CPU threads of the machine used for this work, one selected-CI solve at the matched dimension takes 0.01 to 0.02~s, the exact diagonalization that defines the reference takes 0.1 to 3.8~s, and one post-processing pass on a measured count set, comprising post-selection, three rounds of configuration recovery and the subspace diagonalization, takes 0.07 to 0.17~s. Against these the quantum measurements consumed 317~s of charged quantum processor time on ibm\_cleveland across all five jobs of this work, and 2000 shots on each of 36 circuits on IonQ Forte-1. At this size the classical cost is not the binding constraint and no cost comparison favours the sampled subspace; the active spaces were chosen small enough to be diagonalized exactly, which is what makes the verification possible and what removes any cost argument. Where the two costs would cross is a question about windows larger than any treated here, and it is not settled by these systems. The per-system times and the job records are in Appendix~\ref{app:si}.

% Sections 8 to 10 and the back matter of the merged manuscript. The
% discussion and the limitations merge the two source lists and drop the
% duplicates; the conclusions are new and state one argument. B's
% acknowledgement said that no quantum hardware was used, which is no longer
% true once A's hardware sections are in, and it is replaced.

\section{Discussion}

The question this work set out to answer is when a correlated initial state is worth its preparation cost in sample-based quantum diagonalization. The answer has turned out to depend on a property of the reaction coordinate rather than of the molecule, and the property has two parts.

The first is the breaking of an electron pair. Where a pair breaks, the aufbau determinant loses weight quickly, and a frontier state built in a four-orbital window recovers most of it. Where only an unpaired electron moves, the aufbau determinant holds, and there is little for a correlated state to carry. Both of the paths compared here are open-shell at every geometry, so the distinction is not between open and closed shells.

The second is a change in the mean-field solution itself. Two restricted open-shell solutions cross along the N--OH coordinate, and the one that is lower changes between 1.85 and 1.95~\AA. A calculation that follows whichever solution the previous geometry converged to therefore reports a barrier that is an artifact of the continuation. We obtain the barrier by converging both solutions at every geometry and keeping the lower. The back-oxidation step shows the same sensitivity in a sharper form: a fragment-guess unrestricted solution for the semiquinone--oxygen complex lies up to 36.6~kcal/mol below the solution reached by a default guess, and the electron transfer that the default guess reports is an artifact of the higher solution. For a drug whose selectivity rests on the competition between radical formation and back-oxidation, that is the difference between a futile cycle and none.

The two failures call for different responses. A broken pair is a reason to prepare a correlated state and to place the active space at the bond that breaks. A switching reference is a reason to converge both solutions before anything else is done, because no choice of initial state repairs an orbital basis that is qualitatively wrong. A restricted open-shell reference keeps the $\sigma$ pair coupled and the correlation never enters the window, so a calculation run on that basis appears to converge while describing the wrong physics.

The diagnostics ordinarily used to detect either condition are unreliable. A window test settles the closed-shell case: enlarging the active space from six to ten orbitals lowers the CASSCF energy by 54 to 62~mE\textsubscript{h} in both the quinone core and the reduced tirapazamine product, while the NEVPT2 total energy moves by five~mE\textsubscript{h}, so the correlation that depresses the leading-determinant weight to 0.81 is dynamical. A single open shell on the same aromatic system does not change this. For the open-shell paths the spin contamination of the unrestricted solution is nearly equal at two geometries whose aufbau weights differ by a factor of two. What survives is narrower: a window compared against a larger window, a reference solution compared against the other solution, and a geometry compared against the next geometry along the path.

On the method, the frontier initial state buys sampling cost rather than accuracy, and the measurement at equal subspace dimension says how much of each. At a fixed sample count the error halves where a pair is broken. At equal dimension the reduction is 8.8 per cent, with a standard error of 1.7 over sixteen rows, where the aufbau determinant is degraded and nothing where it is intact. At the most strongly correlated geometry the size of the subspace accounts on a logarithmic scale for 89 per cent of the gain and its quality for 11 per cent; that split is a decomposition of that one geometry. The hardware results show the same mechanism on a device: the frontier circuit reaches at 10000 shots what the reference control needs of order 70000 shots to reach on the tirapazamine path, under the interpolation stated in Section~\ref{sec:shots}, and the two converge as the budget grows. A single error at a single budget does not establish the effect, and a budget large enough to saturate the subspace will hide it.

A control circuit must be matched to the frontier circuit in two-qubit gate count. The amount of replacement noise a circuit receives grows with that count, so an unmatched control measures the compilation and not the initial state. With matched controls the asymmetry is clean. On IonQ Forte-1 the reference control reproduces the noiseless Hartree--Fock error to every digit reported and recovers a subspace of dimension one in four of seven systems, while on ibm\_cleveland the frontier circuit falls below its own noiseless value in all seven and the control does not. We read this as evidence that replacement noise enlarges the sampled subspace when it acts on a seed that already overlaps the correlating determinants, and not as a general statement about noise channels. Matching the two-qubit gate count does not equalize readout error, qubit connectivity or transpiled depth.

The standing of the method against classical alternatives must be stated plainly. At matched subspace dimension a selected configuration interaction is more accurate than the sampled subspace in all seven ibm\_cleveland frontier runs of Table~\ref{tab:A7}, by 2 to 13~mE\textsubscript{h}, and both remain 7 to 82~mE\textsubscript{h} above the top-weight benchmark of the same dimension, which uses the exact solution to choose its determinants and is not available in a calculation. The active spaces here are classically tractable by construction, since every reference energy is an exact diagonalization. We therefore do not claim a quantum advantage. What differs between the two approaches is how their cost grows: a selected-CI iteration screens candidates against the full determinant space, while the sampler and the reduced diagonalization grow with the number of distinct configurations observed. Where those curves cross is not decided by the windows studied here.

The matched-dimension comparison also indicates that the sampled subspace does not merely hold fewer configurations than a subspace of the same size chosen from the exact solution, but holds different ones. A residual-driven expansion of the subspace is the natural route to closing that gap, and we leave it to a separate study.

The selection rule itself turns out to matter more than its size. At the same geometries and in the same basis, a window of 731808 determinants chosen by the occupation crossing of a broken-symmetry density gives a total variational energy 107 to 168~mE\textsubscript{h} below a window of 2208492 determinants chosen by projection onto the valence orbitals of the reacting atoms. The two windows divide the orbitals into core and active differently, so this is a comparison of variational energies rather than of correlation energies. Both windows contain the reacting bond; only one is selected by correlation. For a practitioner this is the cheapest of the improvements reported here, since it changes no circuit and no budget.

For drug modelling the practical content is modest and specific. The electronic structure of the activation step of both drugs can be obtained on present hardware, at errors of tens of mE\textsubscript{h} against an exact diagonalization of the same active space, provided the reference solution is selected explicitly and the active space is placed at the reduction site. The quantities that matter pharmacologically, the reduction potential and the barrier that sets the competition between radical formation and back-oxidation, are differences along a path, and Section~\ref{sec:relative} shows that the errors of the sampled subspaces do not cancel in those differences. Closing that gap is a question of active-space size and sampling efficiency, not of device error alone.

\section{Limitations}

\paragraph{Electronic structure.} The basis is def2-SVP for the diagnostics and the sampling calculations, and def2-TZVP for the single-point energies along the dissociation path, so absolute energies are not converged. The dissociation energy changes by less than 2~kcal/mol between the two bases at the multireference level, which bounds the effect on the quantities compared. Geometries along the dissociation path are relaxed with B3LYP/def2-SVP under a distance constraint on a grid of 0.05~\AA, the O\textsubscript{2} approach scans and the C--NH\textsubscript{2} scan are rigid, and no transition state was located, so the reported maxima are the maxima of a particular path and cannot be converted into rate constants. All calculations are in the gas phase, and the back-oxidation step in particular is governed by solvent reorganization, which is absent here. The conclusion that the leading-determinant weight reflects dynamical rather than static correlation in the closed-shell fragments rests on a window test at def2-SVP with active spaces of six and ten orbitals, and compares two windows rather than extrapolating to the complete space.

\paragraph{Scope of the criterion.} The criterion is established on one molecule and two bonds. The homolysis of the C--NH\textsubscript{2} bond is not a step of the activation mechanism of tirapazamine; it is a controlled positive case of electron-pair breaking in the same molecule and at the same level of theory as the hydroxyl release. A mechanistically relevant homolysis, such as the ring opening of the benzotriazinyl radical, would require constrained optimizations along the path. Generality remains to be tested on other open-shell systems, and in particular on transition-metal centers, where the number of strongly correlated orbitals is larger than the four-orbital window used here. The anthracycline is represented by its quinizarin chromophore, a truncation supported by the spin density of the full radical anion, 96.7 per cent of which lies on the chromophore; that density is computed with a single-reference method, and we have not shown directly that the multireference character of the full molecule is confined to the chromophore.

\paragraph{The equal-dimension measurement.} The control on the selection rule rests on four geometries rather than ten, and only one of them has a degraded aufbau determinant. The estimate of the residual in the CAS(15e,13o) window, $-11.75 \pm 6.08$ per cent, therefore comes from four rows at a single geometry and is correspondingly uncertain. It agrees in sign and magnitude with the twelve rows of the CAS(11e,12o) window, and the pooled figure is dominated by the latter. The reference state throughout is the exact solution of a fixed active space rather than the full configuration interaction limit, so what is measured is the quality of an initial state within a window and not an absolute accuracy.

\paragraph{Tractability of the windows.} The active spaces span 5400 to 2.2 million determinants and are solved exactly, by construction, so that the error can be measured against a reference. They are not spaces that require a quantum computer, and the comparisons against selected configuration interaction and against the best subspace of the same dimension are comparisons in a regime where the classical method is cheap. They bound what the sampled subspace achieves here; they do not bound what it would achieve in a window where exact diagonalization is out of reach.

\paragraph{The prepared state.} The circuits prepare an approximate frontier state. At the barrier geometry it keeps 99.0 per cent of the exact frontier-state weight, and the remaining difference in noiseless error is 1.1~mE\textsubscript{h}. The circuits of the seven-system set prepare a chain of two to four determinants carrying 98.5 to 99.9 per cent of the frontier-state weight; a state-vector check reproduces the target amplitudes to six digits, but the truncation is part of the prepared state and not a numerical detail.

\paragraph{The hardware comparison.} It covers one molecule on two devices, and the frontier-state advantage on the trapped-ion device and its masking on the superconducting device rest on the ten geometries of the TPZ path. Matching the control circuits in two-qubit gate count does not match them in readout error, in the physical qubits chosen by the transpiler, in connectivity or in depth; for the 24-qubit and 20-qubit systems the mapped control is six layers deeper than the frontier circuit. The semiquinone--oxygen complexes are the weakest part of the set: their errors are near 140~mE\textsubscript{h} because the window holds 213444 determinants with three open shells and 10000 shots recover 7 to 20 configurations, and the advantage is correspondingly small. Conclusions about the back-oxidation step rest on the classical multireference calculations and not on the hardware runs. The marginal intervals quoted beside individual energies are the 16th and 84th percentiles of the resampled distribution and are not confidence intervals; whether a gain is resolved is decided by the paired resampling of the difference. The IonQ service returns aggregated outcome probabilities rather than single-shot records, which we multiply by the shot count and round, so the intervals do not include the uncertainty of the service's own error mitigation.

\paragraph{Circuit cost.} A Krylov vector at the largest active-space size used here costs $4.7 \times 10^{5}$ two-qubit gates when the Hamiltonian is simulated by a first-order Trotter step compiled term by term. That figure belongs to one scheme and is not a lower bound over all methods of Hamiltonian simulation. The simulated sampling reported alongside the hardware runs carries no shot noise beyond the finite sample, no Trotter error and no device noise.

\paragraph{Beyond the electronic problem.} The electronic results are not connected to a pharmacokinetic or pharmacodynamic model. The competition between radical formation and back-oxidation sets the oxygen dependence of a cell-survival model, but making that link requires rate constants, and therefore the transition states that are absent here.

\section{Conclusions}

A single energy from a sample-based diagonalization cannot be read. It carries the initial state, the size of the subspace that the shots returned, and the device at once. This work separates the three on one problem and gives what each is worth.

Whether a correlated initial state is worth its preparation cost in sample-based quantum diagonalization is decided by the reaction coordinate and not by the molecule. Open-shell character does not decide it. What decides it is whether the single-determinant reference is degraded, and two mechanisms degrade it. Breaking an electron pair lowers the weight of the aufbau determinant from 0.83 to 0.37 along one path of the protonated tirapazamine radical, while moving an unpaired electron lowers it only to 0.72 along the other; both paths are open-shell at every geometry. A change in the mean-field solution does something different and worse, since it leaves the orbital basis qualitatively wrong, and a restricted open-shell reference hides the multireference character of a homolysis altogether.

The active space must follow the chemistry twice over. A window chosen by orbital index does not contain the reacting bond, and among the windows that do, the one selected by the occupation crossing of a broken-symmetry density reaches a variational energy 107 to 168~mE\textsubscript{h} lower than a window three times its size selected by projection onto the reacting atoms.

What the correlated state buys is sampling cost. At a fixed sample count it halves the energy error where a pair is broken. At equal subspace dimension, reached by growing the sample count to a target dimension and corrected locally for the overshoot, it reduces the error by 8.8 per cent, with a standard error of 1.7 over sixteen rows and a row-to-row spread of 6.8, where the aufbau determinant is degraded and by nothing where it is intact. At the most strongly correlated geometry the gain divides 89 to 11 between the size of the subspace a budget returns and its quality; that split is a decomposition of that one geometry and not a constant of the method. The residual is of the same sign and size in a second active space that shares only three to five of its directions with the first, at the one geometry there where the aufbau determinant is degraded. On hardware at $K = 1$ the frontier state gives the lower error in all seven systems on both devices with gate-matched controls, with thirteen of fourteen system--device pairs resolved by paired resampling. The circuit cost of preparing the state and of a Krylov step is given in Section~\ref{sec:cost} for one Trotter scheme.

At matched subspace dimension a classical selected configuration interaction remains the more accurate of the two in these windows, by 2 to 13~mE\textsubscript{h}, and both remain well above the top-weight benchmark of the same dimension. The deficit is therefore one of which configurations are reached rather than of the diagonalization that follows, and a residual-driven expansion of the subspace is the natural route to closing it. That the deficit can be stated at all is the point of the four conditions used throughout: an explicit rule for the reference solution, a window that contains the reacting bond, a control matched in two-qubit gate count, and a classical baseline at the dimension each run reaches. Each is checked before a shot is spent, and a comparison that meets them is interpretable whichever way it comes out.

\section*{Acknowledgements}
This work was supported by Korea National Research Foundation (NRF) grant No. NRF-RS-2026-25612745, ICT R\&D program of IITP-2023-2021-0-01810, RS-2023-00225385, AFOSR grant FA2386-22-1-4052. The work was partly supported by the Cleveland Clinic Quantum Start-up Catalyzer Program and Amazon Web Services. The author acknowledges the use of IBM Quantum services for this work through the Cleveland Clinic's Quantum Start-up Catalyzer Program. The views expressed are those of the author, and do not reflect the official policy or position of IBM or the IBM Quantum team. This work was also supported by the National Quantum Laboratory at Maryland (QLab). The author acknowledges QLab for providing quantum computing resources on IonQ devices for this work. The views expressed are those of the author, and do not reflect the official policy or position of IonQ.

The author used Claude (Anthropic) for code development, numerical calculations and drafting of the manuscript, and Codex (OpenAI) for independent verification of the results. The author reviewed all results and text and takes full responsibility for the content.

\section*{Conflicts of interest}
D. Ahn is a co-founder of Singularity Quantum Inc. and holds an equity interest in the company.

\section*{Data availability}
The geometries, the active-space Hamiltonians, the transpiled circuits, the measured counts, the sampling results and the scripts that produce every figure and table of this work are deposited at figshare under DOI \href{https://doi.org/10.6084/m9.figshare.35010892}{10.6084/m9.figshare.35010892}, released under CC BY 4.0 with the scripts under the MIT licence. Appendix~\ref{app:si} lists the contents of the archive.

\clearpage

% Appendix A, carried from manuscript A. The notation already uses
% gamma_0 = |beta_0|^2, which is why the merged manuscript keeps the squared
% convention throughout. The statements and proofs are unchanged.

\appendix
% Appendix equations are numbered A1, A2, ... so that they do not continue
% the main-text sequence.
\setcounter{equation}{0}
\renewcommand{\theequation}{A\arabic{equation}}

\section{Frontier orbitals and sample-based Krylov sampling}
\label{app:noise}

In this appendix we combine the frontier-orbital picture of Fukui \cite{Fukui1952} with the sampling theory of sample-based quantum Krylov solvers developed by the author and Park \cite{AhnPark2026a,AhnPark2026b}. That work treats a positive-definite linear system $Ax = b$ with a Galerkin reconstruction. The same structure appears for the eigenvalue problem $H\Phi_0 = E_0 \Phi_0$ when the Galerkin solve is replaced by a Rayleigh--Ritz diagonalization. The exact solution $x$ corresponds to the ground state $\Phi_0$, the right-hand side $b$ to the initial state $\psi_0$, the energy-norm error to the energy error $E(S) - E_0$, and the largest eigenvalue $\lambda_{\max}$ to the spectral width $E_{\max} - E_0$. The correspondence is structural only. The energy-norm bounds of that work and the Ritz-energy bounds below are different theorems, and the latter are proved here.

The results below account for three observations of the main text: the gain of the frontier state at $K = 1$, its disappearance at larger $K$, and the asymmetric role of noise-generated configurations on the two devices.

\subsection{Orbital basis as measurement basis}

Let $|z\rangle$ denote the Slater determinants built from a chosen set of active orbitals. Another orbital set is related to it by an orbital rotation $U = \exp(\hat{\kappa})$, where $\hat{\kappa} = \sum_{ps} \kappa_{ps} a_p^{\dagger} a_s$ and the matrix $\kappa$ is anti-Hermitian. The rotation $U$ has an efficient circuit. Measuring in the determinant basis of the rotated orbitals is therefore a measurement in a general orthonormal basis. In this language the choice of the active orbitals is the choice of the measurement basis. The canonical HOMO/LUMO orbitals and the reaction-center orbitals obtained by projection onto the valence atomic orbitals of the reacting atoms are two points on the Grassmann manifold of active subspaces.

For the Krylov states $|\psi_k\rangle = \exp(-iHk\Delta t)|\psi_0\rangle$, $k = 0, 1, \ldots, K-1$, sampled with $M/K$ shots each, the outcome law is
\begin{equation}
q(z) = \frac{1}{K} \sum_{k=0}^{K-1} |\langle z | \psi_k \rangle|^2 .
\end{equation}
We write $H = \sum_n E_n |\Phi_n\rangle\langle\Phi_n|$, $\beta_n = \langle \Phi_n | \psi_0 \rangle$, $c(z) = \langle z | \Phi_0 \rangle$, and $\gamma_0 = |\beta_0|^2$ for the weight of the initial state on the ground state. This is the quantity written $\gamma_0$ throughout the main text.

\subsection{Ritz optimality and monotonicity}

Let $S$ be the set of sampled determinants after the alpha/beta string union, $V(S)$ its span, and $E(S)$ the lowest eigenvalue of $H$ in $V(S)$.

\begin{lemma}[Ritz optimality]
\label{lem:ritz}
$E(S)$ is the minimum of the Rayleigh quotient $\langle v|H|v\rangle / \langle v|v\rangle$ over $v$ in $V(S)$, and $E(S) \geq E_0$. If $S \subseteq S'$, then $E(S') \leq E(S)$.
\end{lemma}

\begin{proof}
The first statement is the Rayleigh--Ritz principle, which underlies subspace eigensolvers generally. The second follows because $V(S) \subseteq V(S')$.
\end{proof}

Lemma~\ref{lem:ritz} replaces the C\'{e}a property of the linear-system theory. It has three consequences for the main text. In our algorithm the subspace is the Cartesian product of the sampled alpha and beta string sets, and $S$ denotes all determinants of this product. Adding strings to either set enlarges the product, so the nesting $S \subseteq S'$ holds whenever the string sets are nested. First, the symmetric alpha/beta string union enlarges both string sets, so it cannot raise the error. Second, the electron-number filter removes shots, not strings that also appear in accepted shots. Third, for a fixed set of accepted shots, configuration recovery only adds strings, so the added strings, including those produced by hardware noise, cannot raise the error.

The third consequence explains why the hardware errors of the frontier circuits lie below their noiseless values, but it does not by itself explain the comparison with the control. A gate-matched control receives a comparable amount of noise and therefore a comparable opportunity to add strings, yet on IonQ Forte-1 it reproduces the noiseless reference error to every digit reported. Monotonicity guarantees that added strings cannot hurt; it does not guarantee that any useful string is added. Which strings appear is set by the prepared state.

\subsection{Energy error and sample complexity}
\label{app:bound}

\begin{theorem}[Energy error]
Let $w(S)$ be the weight of the ground state outside $S$, that is, the sum of $|c(z)|^2$ over all $z$ not in $S$, and assume $w(S) < 1$. Let $E_{\max}$ be the largest eigenvalue of $H$ in the same particle-number and $S_z$ sector, with the spin penalty of the main text included in $H$. Then
\begin{equation}
E(S) - E_0 \leq (E_{\max} - E_0)\, w(S) .
\end{equation}
\end{theorem}

\begin{proof}
Write $w$ for $w(S)$. Let $\Pi$ be the projector onto $V(S)$, $v = \Pi \Phi_0$ and $r = (1 - \Pi)\Phi_0$, so that $v = \Phi_0 - r$, $\|r\|^2 = w$ and $\|v\|^2 = 1 - w$. Since $(H - E_0)\Phi_0 = 0$ we have $\langle v | (H - E_0) | v \rangle = \langle r | (H - E_0) | r \rangle$. Expand $r$ in the eigenbasis of $H$ as $r = \sum_n c_n \Phi_n$. Its component on the ground state is $c_0 = \langle \Phi_0 | (1 - \Pi) | \Phi_0 \rangle = 1 - \|\Pi\Phi_0\|^2 = w$, so the weight of $r$ on the excited states is $\|r\|^2 - |c_0|^2 = w - w^2 = w(1-w)$. That component alone contributes, and therefore
\begin{equation}
\langle r | (H - E_0) | r \rangle = \sum_{n \geq 1} |c_n|^2 (E_n - E_0) \leq (E_{\max} - E_0)\, w(1-w) .
\end{equation}
Dividing by $\|v\|^2 = 1-w$ and using Lemma~\ref{lem:ritz} gives the bound. Bounding $\langle r | (H - E_0) | r \rangle$ by $(E_{\max} - E_0)\,w$, which ignores that part of $r$ lies along $\Phi_0$ and costs nothing, would give the same result weakened by a factor $1/(1-w)$.
\end{proof}

The bound is stated for the operator that is diagonalized. In this work that operator is $H + \lambda (S^2 - s(s+1))$, so $E_0$, $E_{\max}$ and $\Phi_0$ are those of the penalized operator, and the reported energies are expectation values of $H$ alone in the resulting vector. The shift is linear rather than quadratic in the spin operator, which suffices here because in both cases treated the target multiplicity is the lowest available in its $(n_\alpha, n_\beta)$ sector, so $S^2 - s(s+1) \geq 0$ throughout and the shift acts as a penalty. The two energies coincide when the vector is a spin eigenstate of the target multiplicity, which is the regime the penalty enforces, and the bound is not a variational bound on the expectation value of $H$ when it is not.

The probability that $z$ is never observed in $M$ shots is at most $\exp[-M q(z)]$. Hence the expected missed weight is at most the sum of $|c(z)|^2 \exp[-M q(z)]$ over all $z$.

\begin{corollary}[High-probability budget]
Assume shots are drawn independently, and that the $M/K$ shots of each Krylov state are drawn from that state's own outcome law. Let $\mathcal{E}(\epsilon)$ be a set of determinants whose missed weight, the sum of $|c(z)|^2$ over $z$ not in $\mathcal{E}(\epsilon)$, is at most $\epsilon < 1$. Let $q_{\min}(\epsilon)$ be the smallest value of $q(z)$ on $\mathcal{E}(\epsilon)$. For $0 < \delta < 1$, if
\begin{equation}
M \geq \frac{\ln[|\mathcal{E}(\epsilon)| / \delta]}{q_{\min}(\epsilon)} ,
\end{equation}
then with probability at least $1 - \delta$ every element of $\mathcal{E}(\epsilon)$ is observed, and $E(S) - E_0 \leq (E_{\max} - E_0)\, \epsilon$.
\end{corollary}

\begin{proof}
A union bound shows that some element of $\mathcal{E}(\epsilon)$ is missed with probability at most $\delta$. On the complementary event $w(S) \leq \epsilon$, and the energy-error bound applies.
\end{proof}

Because the product closure adds determinants that were not sampled, this is a conservative sufficient condition, and shots and determinants are not in one-to-one correspondence. The prefactor $E_{\max} - E_0$ is also conservative. It can be replaced by the mean excitation energy $\langle r | (H - E_0) | r \rangle / \|r\|^2$ of the missed part, which is much smaller when the missed determinants are low-lying.

\subsection{Weight floor and the role of $K$}

\begin{theorem}[Dephased law]
Assume that $E_0$ is nondegenerate. Let $P(E)$ be the spectral projector of $H$ onto the eigenvalue $E$, and let $q_{\infty}(z)$ be the sum of $|\langle z | P(E) \psi_0 \rangle|^2$ over all eigenvalues $E$. Then
\begin{equation}
q_{\infty}(z) \geq \gamma_0 \, |c(z)|^2 .
\end{equation}
\end{theorem}

\begin{proof}
The term $E = E_0$ equals $|\beta_0|^2 |c(z)|^2$, and all other terms are nonnegative.
\end{proof}

This is the eigenvalue analogue of the support-completeness theorem of the linear-system theory. In the linear system the weights $1/\lambda$ protect the solution support. Here the ground-state term alone gives the floor, and its weight is $\gamma_0$. Substituting into the budget condition, the sufficient budget in the dephased limit becomes $M \geq \ln[|\mathcal{E}(\epsilon)|/\delta] / (\gamma_0 c_{\min}^2)$, where $c_{\min}^2$ is the smallest $|c(z)|^2$ on $\mathcal{E}(\epsilon)$. The budget is therefore inversely proportional to the weight of the initial state on the ground state. This statement holds in the dephased limit only, and is not the explanation of the hardware results reported here, which are taken at $K \leq 8$.

Dephasing requires $K |\sin[(E_n - E_0)\Delta t / 2]| \gg 1$ for the pairs that carry the ground state. With $\Delta t = \pi/(E_{\max} - E_0)$ and low-lying gaps much smaller than $E_{\max} - E_0$, this requires $K \gg 2(E_{\max} - E_0) / [\pi (E_n - E_0)]$, which is of order one hundred for the lowest excitation of the systems studied here. At the values of $K$ used in this work the outcome law is therefore far from dephased. The growth of the sampled support at those values of $K$ is an observation of the main text, described by the short-time expansion that follows, and not a consequence of the dephased law.

\begin{corollary}[The $K = 1$ case]
For $K = 1$, $q(z) = |\langle z | \psi_0 \rangle|^2$. A determinant outside the support of $\psi_0$ is never observed, and $E(S)$ is at best the Ritz value in the span of that support. For the reference determinant as initial state, $S$ contains only that determinant, and $E(S)$ is its own expectation value.
\end{corollary}

This is the content of the control experiments. All hardware runs of this work use $K = 1$, so on a noiseless device the reference circuit can return nothing but its own energy. The measured IonQ control values coincide with the noiseless reference error to the digits reported, which shows that for a circuit of two to four two-qubit gates on that device the departure from the ideal law is too small to populate any new determinant.

\begin{proposition}[Short-time support growth]
Let $\bar{H} = H - \langle \psi_0 | H | \psi_0 \rangle$ and let $t = k\Delta t$. For $z$ outside the support of $\psi_0$,
\begin{equation}
\langle z | \psi_k \rangle = e^{-i \langle H \rangle t} \left[ -i t \, \langle z | H | \psi_0 \rangle + R_z(t) \right], \qquad
|R_z(t)| \leq \tfrac{1}{2} t^2 \, \| \bar{H}^2 \psi_0 \| .
\end{equation}
\end{proposition}

\begin{proof}
Factor $\exp(-iHt) = e^{-i\langle H \rangle t} \exp(-i\bar{H}t)$ and expand the second factor with the integral form of the Taylor remainder, $\exp(-i\bar{H}t) = 1 - i t \bar{H} - \int_0^t (t-s)\, \bar{H}^2 \exp(-i\bar{H}s)\, \mathrm{d}s$. Since $\langle z | \psi_0 \rangle = 0$ the leading term vanishes and $\langle z | \bar{H} | \psi_0 \rangle = \langle z | H | \psi_0 \rangle$. The remainder obeys $|R_z(t)| \leq \| \int_0^t (t-s) \bar{H}^2 \exp(-i\bar{H}s) \psi_0 \,\mathrm{d}s \| \leq \tfrac{1}{2} t^2 \|\bar{H}^2 \psi_0\|$, because $\exp(-i\bar{H}s)$ is unitary.
\end{proof}

The bound is absolute and not relative, so the size of a single matrix element does not by itself control the relative error of the leading term: the expansion is useful for those $z$ whose coupling $|\langle z | H | \psi_0 \rangle|$ is not small compared with $\tfrac{1}{2} t \|\bar{H}^2 \psi_0\|$. In the regime $t \|\bar{H}\psi_0\| \ll 1$ the leading term was found to agree with the propagated probabilities to within ten percent for the cases examined.

This explains the $K$-dependence reported in the main text. The Krylov states of the reference determinant acquire a correlating double excitation at a rate set by its coupling to that determinant. With $M/K$ shots per state, the expected number of its observations in the first $K$ states is $(M/K)(\Delta t)^2 |\langle z | H | \psi_0 \rangle|^2 (0^2 + 1^2 + \cdots + (K-1)^2)$. The frontier state contains that determinant already at $k = 0$. The two initial states therefore differ mainly until the Krylov states of the reference have sampled the determinants that carry most of the correlation, which is why the advantage of the frontier state is largest at $K = 1$ and vanishes by $K = 4$.

\subsection{Frontier orbitals and the essential set}

\begin{rationale}[Frontier ordering, perturbative heuristic]
In the M\o{}ller--Plesset partitioning, the first-order amplitude of a double excitation $ij \rightarrow ab$ is
\begin{equation}
c(ij \rightarrow ab) = \frac{\langle ab \| ij \rangle}{\varepsilon_i + \varepsilon_j - \varepsilon_a - \varepsilon_b} ,
\end{equation}
where $\varepsilon_i$ are the orbital energies. The denominator is smallest in magnitude when $i$ and $j$ are the highest occupied orbitals and $a$ and $b$ the lowest unoccupied orbitals. For comparable integrals, the largest amplitudes of the ground state, and hence the essential set $\mathcal{E}(\epsilon)$, therefore lie in the frontier window.
\end{rationale}

This is the perturbative content of Fukui's observation that the HOMO--LUMO interaction dominates the second-order interaction energy. In the reaction-center basis the window orbitals are localized on the reacting atoms, so the exchange integrals $\langle ab \| ij \rangle$ of the window excitations are also large.

The rationale is a heuristic, not a theorem. Coupling integrals, orbital localization, near-degeneracy and strong correlation can override the energy denominators, and it does not show that the essential determinants of a strongly correlated state lie in the window. In this work it serves as the motivation for the window: Fukui's theory suggests where to look, the window choice is our design, and the hypothesis that it gives a useful initial state is tested by the theorem below, by the numerical results, and by the classical and hardware controls of the main text. The windows used here are not canonical frontier orbitals. They are obtained by projection onto the valence atomic orbitals of the reacting atoms, in the basis of the unrestricted natural orbitals of the chosen reference solution, with a fixed count of occupied and virtual orbitals. Fukui's ordering motivates the count; the orbitals themselves are those of the projection, and their atomic composition is reported in Appendix~\ref{app:si}. The count matters for the chemistry. At the barrier geometry of the tirapazamine path the antibonding orbital of the breaking bond enters the window only when a fifth virtual orbital is retained, and the advantage of the frontier state rises sevenfold with it. An ordering by orbital energy does not say how many virtual orbitals are needed before the bond under study is represented at all.

\begin{theorem}[Weight of the frontier state]
Let $W$ be the window space, that is, the span of all determinants with the core doubly occupied and the remaining electrons in the frontier window. Let $P$ be the projector onto $W$, and let $\tilde{H} = PHP$, restricted to $W$, have the normalized and nondegenerate ground state $\chi$, the frontier state, and the first excited eigenvalue $\tilde{E}_1$. Assume that $E_0$ is nondegenerate and that the gap $\tilde{E}_1 - E_0$ is positive. Let $\omega = \|P\Phi_0\|^2$ be the window weight and $\eta_{\perp} = \|(1 - |\chi\rangle\langle\chi|)\, PH(1-P)\, \Phi_0\|$. Then
\begin{equation}
|\langle \chi | \Phi_0 \rangle|^2 \geq \omega - \frac{\eta_{\perp}^2}{(\tilde{E}_1 - E_0)^2} .
\end{equation}
\end{theorem}

\begin{proof}
Let $u = P\Phi_0 = a\chi + u_{\perp}$, where $u_{\perp}$ lies in $W$ and is orthogonal to $\chi$. Since $P(H - E_0)\Phi_0 = 0$, we obtain $(\tilde{H} - E_0)u = -PH(1-P)\Phi_0$. Taking the component orthogonal to $\chi$ gives $(\tilde{H} - E_0)u_{\perp} = -(1 - |\chi\rangle\langle\chi|)PH(1-P)\Phi_0$, whose norm is $\eta_{\perp}$. On the orthogonal complement of $\chi$ within $W$ the operator $\tilde{H} - E_0$ has eigenvalues at least $\tilde{E}_1 - E_0$, so $\|u_{\perp}\| \leq \eta_{\perp}/(\tilde{E}_1 - E_0)$. Since $|a|^2 = \omega - \|u_{\perp}\|^2$, the bound follows.
\end{proof}

The theorem needs the window Hamiltonian and, through $\omega$ and $\eta_{\perp}$, the exact ground state $\Phi_0$. It is therefore an a posteriori check of the window choice and not a guarantee that can be evaluated before the calculation. The quantity that can be evaluated beforehand is the off-reference weight of the prepared state, one minus the squared weight of its leading determinant, which is read off the window Hamiltonian alone. The main text shows that within one molecule this number orders the measured advantage across three window sizes.

\subsection{Noise as replacement of shots}

Suppose each shot is replaced, independently and with probability $p$, by an outcome drawn from some other distribution. The observed law then satisfies $q'(z) \geq (1-p)\, q(z)$, so the sufficient budget grows at most by the factor $1/(1-p)$. Two consequences follow, and they pull in opposite directions. By Lemma~\ref{lem:ritz}, the configurations that replacement adds cannot increase the error of the retained set. At a fixed number of shots, however, replacement removes ideal samples that would have been useful, which can increase the error relative to a noiseless run of the same length. Monotonicity therefore does not predict that a noisy run will beat its noiseless counterpart, and which of the two effects dominates is an empirical question for each circuit and device.

Which effect dominates depends on the prepared state. On a reference determinant the ideal outcome law is a single bitstring, so replacement can only draw from a distribution unrelated to the ground state, and configuration recovery discards almost all of it. On a state with off-reference weight, replacement acts on a seed that already overlaps the correlating determinants, and the recovered subspace grows. The measured subspace dimensions of the main text follow this pattern, at 48 to 121 for the frontier circuits against 2 to 36 for the gate-matched controls. The pattern is an observation and not a consequence of the argument above.

The amount of replacement is set in part by the compiled two-qubit gate count. A replacement model fitted to the trapped-ion and superconducting data of this work gives a decay of roughly 0.6\% per two-qubit gate. The figure is an effective rate for these circuits on these two devices and not a device specification. A circuit with four two-qubit gates therefore loses a few percent of its shots, while one with twenty loses of order ten percent. Gate count is not the only difference between two circuits of equal depth in that count: readout error, qubit layout, connectivity and circuit depth differ as well, and the comparisons of the main text control the gate count alone. Two consequences are worth stating because they bear on how such experiments should be designed. A control circuit must be matched to the frontier circuit in two-qubit gate count, or it receives a different amount of replacement and the comparison measures the compilation rather than the initial state. And a shallow circuit on a low-error device may generate so few extra configurations that the hardware result reproduces the noiseless one, which is what we observe on IonQ Forte-1 for the oxygen complexes.

The values plotted in the figures are tabulated in Appendix~\ref{app:si}.

\clearpage
% SI 본문을 부록 B로 편입. 원본은 A_SI_body.tex, B_SI_body.tex.
\section{Supporting calculations and data}
\label{app:si}

\subsection{Reference solutions and orbital windows}
\label{si:refsol}

All geometries of the tirapazamine path are reoriented before the electronic-structure step. The ten ring atoms are fitted to a least-squares plane by a singular value decomposition of their centred coordinates, and the molecule is rotated into that frame. The rotation fixes the orientation only and does not alter the geometry. The rigid scan holds the ring in that plane, so the ring is planar there by constraint; the relaxed scan optimizes the remaining coordinates under the bond-length constraint alone and imposes no planarity.

The reference is a restricted open-shell Hartree-Fock solution with density fitting, at most 300 iterations, started from a density projected from a converged solution at a neighbouring geometry; a second-order solver is used when the first-order iteration does not converge. At each geometry both candidate solutions are converged, the one whose singly occupied orbital lies on the ring pi system and the one whose singly occupied orbital lies on the departing hydroxyl, and the one giving the lower CASCI energy in the same window is retained. The fraction of the singly occupied orbital on the hydroxyl fragment is recorded with each solution as the quantity that distinguishes them.

The window is selected by projection onto a fixed list of minimal-basis valence orbitals of the reacting atoms, with a fixed number of occupied and virtual orbitals rather than a threshold on the projection weight. The three window sizes differ only in the number of virtual orbitals retained: seven occupied, one singly occupied and two, four or five virtual orbitals give CAS(15e,10o), CAS(15e,12o) and CAS(15e,13o).

\subsection{Spin projection}

The target multiplicity is imposed by a penalty on the squared total spin, not by a spin-adapted configuration-interaction expansion. The solver minimizes $H + \lambda (S^2 - s(s+1))$ with $\lambda = 0.5$ hartree and s(s+1) = 0.75 for the doublet systems and 0 for the closed-shell systems. The reported energies are expectation values of H alone in the resulting vector, and the achieved value of $\langle S^2 \rangle$ is reported with each result. The same penalty and the same target value are used in the noiseless calculations and in the post-processing of the hardware counts, so that the two are comparable.

\subsection{Multireference perturbation theory}

State-specific NEVPT2 \cite{Angeli2001} is computed on a CASCI reference with three roots requested and the perturbative correction evaluated for the two lowest, with density fitting. The two roots are tracked along the path by three quantities computed from each root's one-particle spin density: the spin population on the hydroxyl fragment, the spin population on the out-of-plane p orbitals, and the expectation value of $\langle S^2 \rangle$. The leading-determinant weight of each root is recorded as well. A root is assigned to the hydroxyl branch when its hydroxyl spin population exceeds one half.

The state-averaged driven similarity renormalization group calculation uses two roots with equal weights of one half each, a flow parameter s = 0.5, and a single reference relaxation step. The reference is the same density-fitted CASCI with the spin penalty of S2, with a configuration-interaction convergence threshold of 1e-10. The reported energies are the relaxed eigenvalues, sorted in ascending order.

Basis sets are def2-SVP for the scans and the diagnostics and def2-TZVP for the single-point multireference energies that enter the reported barrier.

\subsection{Barrier along the path}

\begin{table}[htbp]
\centering
\caption{Energies in kcal/mol relative to the bound radical, def2-TZVP, at the reference solution giving the lower CASCI energy at each geometry. The pi column is the ring solution carried along the path; the best column is the lower of the two solutions; the ref column names which solution that is.}
\label{tab:AS1}
\fitwidth{\begin{tabular}{lcccccc}
\toprule
Point & NEVPT2, pi & NEVPT2, best & ref & SA-DSRG, pi & SA-DSRG, best & ref \\
\midrule
free & 0.0 & 0.0 & pi & 0.0 & 0.0 & pi \\
1.60 & 10.4 & 10.4 & pi & 8.0 & 8.0 & pi \\
1.80 & 13.3 & 13.3 & pi & 15.7 & 15.7 & pi \\
1.85 & 14.1 & 14.1 & pi & 15.5 & 15.5 & pi \\
1.90 & 14.6 & 21.8 & OH & 15.6 & 15.5 & OH \\
1.95 & 15.0 & 20.9 & OH & 16.2 & 14.7 & OH \\
2.00 & 19.8 & 19.8 & pi & 13.6 & 13.6 & pi \\
2.30 & 14.9 & 14.9 & pi & 8.3 & 8.3 & pi \\
3.00 & 2.7 & 2.7 & pi & 0.9 & 0.9 & pi \\
separated & 11.2 & 11.2 & pi & 8.8 & 8.8 & pi \\
\bottomrule
\end{tabular}}
\end{table}
\subsection{Reference solutions along the 13-orbital path}

The active space of each geometry on the tirapazamine path is built from the reference solution retained at that geometry, so the exact energies of that path are exact diagonalizations of a sequence of different active spaces. Which solution is retained is decided by the lower energy in the same window, as in Section~\ref{si:refsol}. Along this path the ring solution is retained at the free radical and at 1.60, 1.90, 2.00, 2.30 and 3.00 \AA and at separation, and the hydroxyl solution at 1.80, 1.85 and 1.95 \AA.

\begin{table}[htbp]
\centering
\caption{The two candidates were converged at the three geometries where the hydroxyl solution is retained, and the margin was computed with the def2-SVP basis in the CAS(15e,13o) window.}
\label{tab:AS2}
\fitwidth{\begin{tabular}{lcccc}
\toprule
Point & Retained & E, retained (hartree) & E, alternative (hartree) & Margin (kcal/mol) \\
\midrule
1.80 \AA & hydroxyl & $-$636.023515 & $-$636.023218 & 0.19 \\
1.85 \AA & hydroxyl & $-$636.035970 & $-$636.022579 & 8.40 \\
1.95 \AA & hydroxyl & $-$636.050165 & $-$636.020903 & 18.36 \\
\bottomrule
\end{tabular}}
\end{table}
\subsection{Composition of the window orbitals}

The window is selected by projection onto a fixed list of valence atomic orbitals of the reacting atoms, so its orbitals are reaction-centred by construction. What that means in practice is set out here as Löwdin populations of each window orbital, summed over chemical groups, in the basis in which the active-space Hamiltonian is written. The orbitals the state-preparation circuits act on are marked.

\begin{table}[htbp]
\centering
\caption{Tirapazamine radical at 1.85 \AA, 12-orbital window. Orbitals 0 to 6 are doubly occupied, 7 is singly occupied and 8 to 11 are empty. The circuit moves a pair from orbital 6 to orbital 8.}
\label{tab:AS3}
\fitwidth{\begin{tabular}{lcccccc}
\toprule
Orbital & Leaving OH & N of N-OH & N-oxide O & Pyrazine ring & Benzo ring & Other \\
\midrule
0 & 0.7 & 6.0 & 17.6 & 73.6 & 1.8 & 0.2 \\
1 & 84.5 & 12.8 & 0.0 & 0.9 & 1.7 & 0.1 \\
2 & 21.9 & 49.1 & 5.9 & 17.2 & 5.8 & 0.1 \\
3 & 32.6 & 28.1 & 6.9 & 29.8 & 2.5 & 0.1 \\
4 & 35.8 & 4.2 & 11.0 & 47.0 & 0.3 & 1.7 \\
5 & 65.4 & 6.8 & 4.4 & 21.4 & 1.0 & 1.0 \\
6 (chain) & 10.6 & 8.6 & 21.3 & 54.0 & 4.0 & 1.6 \\
7 (singly occupied) & 27.1 & 9.9 & 20.0 & 30.9 & 12.0 & 0.2 \\
8 (chain) & 0.2 & 1.2 & 0.0 & 27.9 & 69.7 & 1.0 \\
9 & 0.0 & 1.3 & 0.1 & 0.8 & 95.9 & 1.8 \\
10 & 0.1 & 2.1 & 2.3 & 63.5 & 31.0 & 1.1 \\
11 & 0.0 & 2.6 & 0.8 & 9.6 & 85.4 & 1.5 \\
\bottomrule
\end{tabular}}
\end{table}

\begin{table}[htbp]
\centering
\caption{Tirapazamine radical at 1.85 \AA, 13-orbital window. The occupied block is the same. The circuit distributes a pair over orbitals 6, 8 and 9.}
\label{tab:AS4}
\fitwidth{\begin{tabular}{lcccccc}
\toprule
Orbital & Leaving OH & N of N-OH & N-oxide O & Pyrazine ring & Benzo ring & Other \\
\midrule
6 (chain) & 10.6 & 8.6 & 21.3 & 54.0 & 4.0 & 1.6 \\
7 (singly occupied) & 27.1 & 9.9 & 20.0 & 30.9 & 12.0 & 0.2 \\
8 (chain) & 19.2 & 22.7 & 2.2 & 13.3 & 41.8 & 0.8 \\
9 (chain) & 0.3 & 1.4 & 0.0 & 28.1 & 69.2 & 1.0 \\
10 & 5.6 & 12.2 & 2.2 & 14.8 & 64.0 & 1.2 \\
11 & 2.1 & 10.7 & 0.7 & 51.3 & 34.2 & 1.1 \\
12 & 0.6 & 6.6 & 0.5 & 10.9 & 80.1 & 1.4 \\
\bottomrule
\end{tabular}}
\end{table}

\begin{table}[htbp]
\centering
\caption{Quinizarin core, neutral, 10-orbital window. Occupations are the unrestricted natural occupations from which the window was selected. The circuit moves a pair from orbital 4 to orbital 5.}
\label{tab:AS5}
\fitwidth{\begin{tabular}{lcccccc}
\toprule
Orbital & Occupation & Quinone C=O & Hydroxyl O-H & C bearing OH & Other C & Other H \\
\midrule
0 & 1.9570 & 42.7 & 0.5 & 4.3 & 52.0 & 0.4 \\
1 & 1.8949 & 20.6 & 0.2 & 1.0 & 77.5 & 0.7 \\
2 & 1.8747 & 9.3 & 0.1 & 0.4 & 89.1 & 1.1 \\
3 & 1.8500 & 1.0 & 0.0 & 0.5 & 97.7 & 0.8 \\
4 (chain) & 1.7955 & 14.3 & 7.9 & 38.7 & 38.8 & 0.2 \\
5 (chain) & 0.2045 & 40.0 & 1.7 & 7.2 & 50.4 & 0.8 \\
6 & 0.1500 & 14.7 & 2.3 & 14.6 & 66.5 & 1.9 \\
7 & 0.1253 & 1.2 & 0.1 & 1.5 & 95.6 & 1.6 \\
8 & 0.1051 & 3.7 & 5.9 & 40.7 & 48.5 & 1.1 \\
9 & 0.0430 & 18.3 & 0.7 & 7.0 & 71.2 & 2.7 \\
\bottomrule
\end{tabular}}
\end{table}
\subsection{Reduction energy convention}

The adiabatic one-electron reduction energy of the quinone core is reported as the difference E(anion) - E(neutral) at the NEVPT2 level, each species at its own optimized geometry, in the gas phase and without a zero-point correction. A negative value therefore means that the anion lies lower. The neutral is a closed-shell singlet and the anion a doublet, and both are computed in the window selected for that species.

\subsection{Core model}

The anthracycline is represented by quinizarin, 1,4-dihydroxy-9,10-anthraquinone. This retains the quinone carbonyls of ring C and the two peri hydroxyl groups, and replaces the daunosamine sugar, the ring-A substituents and the methoxy group of doxorubicin by hydrogen atoms at the severed bonds. The truncation is justified by the spin localization of the full molecule: in the radical anion of doxorubicin at the unrestricted Kohn-Sham level with the B3LYP functional and the def2-SVP basis, 68 atoms and 691 basis functions, the net spin on the 21 core atoms is 1.005 of 1.000, the absolute spin fraction on the core is 96.7\%, and the singly occupied orbital has 97.9\% of its weight on the core.

\subsection{Active spaces}

\begin{table}[htbp]
\centering
\caption{Quinizarin core, semiquinone, 9-orbital window. Orbital 4 is the singly occupied orbital.}
\label{tab:AS6}
\fitwidth{\begin{tabular}{lcccccc}
\toprule
Orbital & Occupation & Quinone C=O & Hydroxyl O-H & C bearing OH & Other C & Other H \\
\midrule
0 & 1.9427 & 13.8 & 0.3 & 1.6 & 83.4 & 0.9 \\
1 & 1.9000 & 10.6 & 0.1 & 0.4 & 87.8 & 1.1 \\
2 & 1.8819 & 1.1 & 0.0 & 0.8 & 97.4 & 0.8 \\
3 & 1.8557 & 8.4 & 8.4 & 42.0 & 40.8 & 0.4 \\
4 (singly occupied, chain) & 1.0000 & 50.7 & 1.2 & 5.8 & 41.7 & 0.6 \\
5 (chain) & 0.1443 & 17.0 & 1.8 & 11.7 & 67.5 & 2.0 \\
6 & 0.1181 & 1.3 & 0.0 & 1.3 & 95.8 & 1.6 \\
7 & 0.1000 & 3.7 & 5.6 & 41.7 & 47.8 & 1.2 \\
8 & 0.0573 & 27.1 & 1.0 & 9.1 & 60.9 & 1.9 \\
\bottomrule
\end{tabular}}
\end{table}
\subsection{Hardware runs}

Circuits are transpiled with optimization level 3 and transpiler seed 7. The native two-qubit gate of ibm\_cleveland is CZ. Measured bitstrings are post-selected on the correct alpha and beta electron numbers, then subjected to three iterations of self-consistent configuration recovery, and the subspace problem is solved with the spin penalty of S2. Each reported value is the median over three recovery seeds. The resampling intervals are the 16th and 84th percentiles of twelve multinomial resamples of the measured counts at the same total shot number; they are not 95\% confidence intervals. They are marginal intervals of a single energy; the resampling of the gain itself is in S12.

The IonQ service returns outcome probabilities after its own error mitigation rather than single-shot records. These are multiplied by the shot count and rounded to give the counts used here, so the resampling intervals do not include the uncertainty of the mitigation, and unmitigated counts were not available.

\subsection{Circuit resources}

\begin{table}[htbp]
\centering
\caption{Two-qubit gate counts and depths of every circuit pair measured in this work. The frontier and control columns before mapping count CNOT and controlled-rotation gates; the mapped columns are CZ counts and depths after transpilation for ibm\_cleveland with optimization level 3 and transpiler seed 7. Depths exclude the final measurement layer. The first row is the experiment of the trapped-ion and superconducting comparison, whose control is not gate-matched; the remaining rows are the matched set.}
\label{tab:AS7}
\fitwidth{\begin{tabular}{lccccc}
\toprule
System & Qubits & Frontier, 2q & Control, 2q & Frontier, CZ and depth & Control, CZ and depth \\
\midrule
TPZ 13-orbital window, 10 geometries & 26 & 7 & 14 & 7, 20 & 14, 48 \\
TPZ 1.85 \AA, 12-orbital window & 24 & 4 & 4 & 4, 14 & 4, 20 \\
TPZ separated, 12-orbital window & 24 & 4 & 4 & 4, 14 & 4, 20 \\
Quinizarin core, neutral & 20 & 4 & 4 & 4, 14 & 4, 20 \\
Semiquinone & 18 & 2 & 2 & 2, 11 & 2, 11 \\
Semiquinone + O2, 2.8 \AA & 22 & 2 & 2 & 2, 11 & 2, 11 \\
Semiquinone + O2, 3.6 \AA & 22 & 2 & 2 & 2, 11 & 2, 11 \\
Semiquinone + O2, 9.0 \AA & 22 & 2 & 2 & 2, 11 & 2, 11 \\
\bottomrule
\end{tabular}}
\end{table}
\subsection{Paired resampling of the gain}

The gain of a system and device is the reference-control error minus the frontier error. It is a difference of two energies, so its uncertainty is obtained by resampling the difference inside one unit rather than by comparing two separately resampled intervals. Each of 200 units draws new counts for both circuits from their own measured multinomials at the measured shot number, solves both with the same configuration-recovery seed, and returns the gain of that unit. The quantiles below are quantiles of those 200 values.

\begin{table}[htbp]
\centering
\caption{The seed-only column holds the counts at their measured values and varies the configuration-recovery seed over twelve values; it is the standard deviation of the gain under that variation alone. The last column repeats the whole resampling with the recovery seed drawn afresh in each unit, so that shot noise and seed choice vary together.}
\label{tab:AS8}
\fitwidth{\begin{tabular}{lccccccc}
\toprule
System & Device & Gain, median & 68\% interval & 95\% interval & P(gain > 0) & Seed only, sd & Shots and seed, 95\% interval \\
\midrule
TPZ 1.85 \AA & IonQ & 0.68 & 0.60 to 0.77 & 0.60 to 0.77 & 0.995 & 0.07 & 0.60 to 0.87 \\
TPZ 1.85 \AA & IBM & 1.07 & 0.88 to 1.38 & 0.69 to 1.55 & 1.000 & 0.17 & 0.64 to 1.48 \\
TPZ separated & IonQ & 3.78 & 3.39 to 4.36 & 2.93 to 4.50 & 1.000 & 0.00 & 2.99 to 4.50 \\
TPZ separated & IBM & 4.33 & 3.41 to 7.48 & 2.72 to 10.91 & 1.000 & 2.01 & 2.80 to 11.63 \\
Quinizarin core, neutral & IonQ & 3.95 & 2.76 to 4.73 & 2.39 to 5.88 & 1.000 & 1.08 & 2.39 to 7.13 \\
Quinizarin core, neutral & IBM & 15.27 & 10.56 to 18.62 & 5.76 to 21.17 & 1.000 & 1.63 & 5.34 to 21.84 \\
Semiquinone & IonQ & 1.15 & 0.89 to 1.15 & 0.89 to 1.15 & 1.000 & 0.00 & 0.89 to 1.15 \\
Semiquinone & IBM & 2.10 & 1.25 to 2.54 & 0.90 to 2.77 & 1.000 & 0.17 & 0.90 to 2.74 \\
Semiquinone + O\textsubscript{2}, 2.8 \AA & IonQ & 0.95 & 0.95 to 0.95 & 0.95 to 0.95 & 1.000 & 0.00 & 0.95 to 0.95 \\
Semiquinone + O\textsubscript{2}, 2.8 \AA & IBM & 1.84 & 1.06 to 2.37 & 0.71 to 2.56 & 1.000 & 0.05 & 0.71 to 2.56 \\
Semiquinone + O\textsubscript{2}, 3.6 \AA & IonQ & 0.70 & 0.65 to 0.86 & 0.65 to 0.91 & 1.000 & 0.00 & 0.65 to 0.91 \\
Semiquinone + O\textsubscript{2}, 3.6 \AA & IBM & 0.84 & -0.08 to 0.95 & -0.14 to 1.12 & 0.740 & 0.54 & -0.15 to 1.14 \\
Semiquinone + O\textsubscript{2}, 9.0 \AA & IonQ & 0.89 & 0.89 to 0.89 & 0.89 to 0.89 & 1.000 & 0.00 & 0.89 to 0.89 \\
Semiquinone + O\textsubscript{2}, 9.0 \AA & IBM & 0.80 & 0.66 to 1.03 & 0.57 to 1.23 & 1.000 & 0.16 & 0.57 to 1.24 \\
\bottomrule
\end{tabular}}
\end{table}
\subsection{Cost of each step}

\begin{table}[htbp]
\centering
\caption{All classical timings are wall times of a single process with two CPU threads on the machine described in the main text. The exact diagonalization is of the whole active space and defines the reference energy. The post-processing pass is one complete treatment of a measured count set: post-selection on the electron numbers, three rounds of configuration recovery, and the diagonalization in the recovered subspace. The selected-CI column is one solve at the cutoff that lands on the measured subspace dimension; finding that cutoff took sixteen solves and 0.1 to 1.0 s in total, and the convergence threshold was 1e-10 with at most 40 iterations.}
\label{tab:AS9}
\fitwidth{\begin{tabular}{lcccccc}
\toprule
System & Determinants & Subspace dimension & Exact diagonalization (s) & Post-processing (s) & Selected CI, one solve (s) & Selected-CI cutoff \\
\midrule
TPZ 1.85 \AA, CAS(15e,12o) & 392 040 & 49 & 2.3 & 0.13 & 0.01 & 1.46e-02 \\
TPZ separated, CAS(15e,12o) & 392 040 & 100 & 3.8 & 0.17 & 0.02 & 1.38e-02 \\
Quinizarin core, neutral, CAS(10e,10o) & 63 504 & 121 & 0.3 & 0.12 & 0.01 & 1.25e-02 \\
Semiquinone, CAS(9e,9o) & 15 876 & 12 & 0.1 & 0.07 & 0.00 & 2.03e-02 \\
Semiquinone + O\textsubscript{2} 2.8 \AA, CAS(11e,11o) & 213 444 & 18 & 2.6 & 0.08 & 0.01 & 1.88e-02 \\
Semiquinone + O\textsubscript{2} 3.6 \AA, CAS(11e,11o) & 213 444 & 20 & 2.6 & 0.08 & 0.01 & 1.88e-02 \\
Semiquinone + O\textsubscript{2} 9.0 \AA, CAS(11e,11o) & 213 444 & 6 & 1.3 & 0.08 & 0.01 & 2.08e-02 \\
\bottomrule
\end{tabular}}
\end{table}

\begin{table}[htbp]
\centering
\caption{The quantum side is the charged processor time returned by the services with the job records.}
\label{tab:AS10}
\fitwidth{\begin{tabular}{lcccccc}
\toprule
Job & Device & Circuits & Shots per circuit & Qubits & Two-qubit gates, all circuits & Charged processor time \\
\midrule
13-orbital path & ibm\_cleveland & 20 & 10 000 & 26 & 210 & 55 s \\
Matched set & ibm\_cleveland & 10 & 10 000 & 18 to 24 & 34 & 29 s \\
Oxygen set & ibm\_cleveland & 6 & 10 000 & 22 & 12 & 18 s \\
Shot scaling, 40 000 & ibm\_cleveland & 4 & 40 000 & 20 to 24 & 16 & 44 s \\
Shot scaling, 160 000 & ibm\_cleveland & 4 & 160 000 & 20 to 24 & 16 & 171 s \\
13-orbital path & IonQ Forte-1 & 20 & 2 000 & 26 & 230 & not returned \\
Matched set & IonQ Forte-1 & 10 & 2 000 & 24 & 32 & not returned \\
Oxygen set & IonQ Forte-1 & 6 & 2 000 & 22 & 15 & not returned \\
\bottomrule
\end{tabular}}
\end{table}
\subsection{Numerical data}

The values plotted in the figures of the main text, and the per-point data behind the tables.

\subsubsection{N-OH dissociation path}

\begin{table}[htbp]
\centering
\caption{Energies relative to the relaxed TPZH radical, in kcal/mol, def2-TZVP on B3LYP/def2-SVP geometries. Where two reference solutions were converged, both are given as $\pi$ / OH; the figure plots the one with the lower CASCI energy.}
\label{tab:AS11}
\fitwidth{\begin{tabular}{lcc}
\toprule
d(N-O) / \AA & SA-DSRG-MRPT2 & NEVPT2 \\
\midrule
1.379 (equilibrium) & 0.0 & 0.0 \\
1.60 & 8.0 & 10.4 \\
1.80 & 15.7 & 13.3 \\
1.85 & 15.5 & 14.1 \\
1.90 & 15.6 / 15.5 & 14.6 / 21.8 \\
1.95 & 16.2 / 14.7 & 15.0 / 20.9 \\
2.00 & 13.6 & 19.8 \\
2.30 & 8.3 & 14.9 \\
3.00 (O-H$\cdot$$\cdot$$\cdot$N complex) & 0.9 & 2.7 \\
SR4317 + $\cdot$OH & 8.8 & 11.2 \\
\bottomrule
\end{tabular}}
\end{table}
\subsubsection{O2 approach}

\begin{table}[htbp]
\centering
\caption{Energies relative to h = 9.0 \AA, in kcal/mol, CAS(11e,11o) spin-adapted CASCI, def2-SVP.}
\label{tab:AS12}
\fitwidth{\begin{tabular}{lcc}
\toprule
h / \AA & TPZ radical anion + O2 & Semiquinone + O2 \\
\midrule
9.0 & 0.00 & 0.00 \\
4.5 & -0.14 & -0.11 \\
3.6 & -0.35 & -0.20 \\
3.2 & +0.16 & +0.21 \\
2.8 & +2.99 & +1.92 \\
\bottomrule
\end{tabular}}
\end{table}
\subsubsection{Hardware advantage}

\begin{table}[htbp]
\centering
\caption{Hartree-Fock error minus frontier error, in mE\textsubscript{h}, CAS(15e,13o) on 26 qubits, SQD at K = 1.}
\label{tab:AS13}
\fitwidth{\begin{tabular}{lccc}
\toprule
d(N-O) / \AA & Noiseless & ibm\_cleveland & IonQ Forte-1 \\
\midrule
equilibrium & +0.8 & +0.7 & +0.7 \\
1.60 & +0.2 & -0.1 & +0.1 \\
1.80 & +3.9 & -0.7 & +5.1 \\
1.85 & +4.2 & -1.6 & +6.5 \\
1.90 & +4.5 & -0.7 & +6.0 \\
1.95 & +4.7 & +12.3 & +8.4 \\
2.00 & +4.9 & -1.4 & +5.8 \\
2.30 & +6.0 & -1.1 & +9.2 \\
3.00 & +6.8 & +6.1 & +6.8 \\
SR4317 + $\cdot$OH & +6.0 & -4.5 & +7.4 \\
**median** & **+4.6** & **-0.7** & **+6.2** \\
\bottomrule
\end{tabular}}
\end{table}
\subsubsection{Off-reference weight and the noiseless advantage}

\begin{table}[htbp]
\centering
\caption{Tirapazamine path, three active-space windows. The off-reference weight is one minus the squared weight of the leading determinant of the prepared chain state. The advantage is the reference-determinant error minus the chain error, from 10 000 noiseless samples against the active-space full configuration interaction energy. Rank correlation 0.968 over all 21 points; 1.000 within the 10-orbital and 13-orbital sets and 0.800 within the 12-orbital set. The two 12-orbital geometries each appear twice, once for each converged reference solution; the two solutions give the same off-reference weight and advantages that differ in the fifth decimal, which is why the advantage is quoted to four places in those four rows.}
\label{tab:AS14}
\fitwidth{\begin{tabular}{lccc}
\toprule
Point & Orbitals & Off-reference weight & Advantage (mE\textsubscript{h}) \\
\midrule
1.60 \AA & 10 & 0.00622 & 5.11 \\
free & 10 & 0.00735 & 5.97 \\
1.95 \AA & 10 & 0.01430 & 7.23 \\
2.00 \AA & 10 & 0.01453 & 7.39 \\
separated & 10 & 0.01599 & 8.26 \\
2.30 \AA & 10 & 0.01611 & 8.32 \\
3.00 \AA & 10 & 0.01784 & 9.07 \\
1.85 \AA, ring $\pi$ reference & 12 & 0.00073 & 0.6040 \\
1.85 \AA, hydroxyl reference & 12 & 0.00073 & 0.6040 \\
separated, ring $\pi$ reference & 12 & 0.00464 & 2.5568 \\
separated, hydroxyl reference & 12 & 0.00464 & 2.5568 \\
1.60 \AA & 13 & 0.00014 & 0.21 \\
free & 13 & 0.00081 & 0.80 \\
1.80 \AA & 13 & 0.00671 & 3.94 \\
1.85 \AA & 13 & 0.00727 & 4.22 \\
1.90 \AA & 13 & 0.00768 & 4.47 \\
1.95 \AA & 13 & 0.00801 & 4.68 \\
2.00 \AA & 13 & 0.00836 & 4.90 \\
separated & 13 & 0.01040 & 5.98 \\
2.30 \AA & 13 & 0.01043 & 6.03 \\
3.00 \AA & 13 & 0.01232 & 6.83 \\
\bottomrule
\end{tabular}}
\end{table}
\subsubsection{Single-reference controls}

\begin{table}[htbp]
\centering
\caption{def2-SVP, CAS(10,10) from unrestricted natural orbitals. The window test compares CASSCF and NEVPT2 in six and ten orbitals.}
\label{tab:AS15}
\fitwidth{\begin{tabular}{lccccc}
\toprule
Molecule & $\langle$S$^{2}$$\rangle$ & $c_0^2$ & CASCI $-$ ref (mE\textsubscript{h}) & $\Delta$CASSCF (mE\textsubscript{h}) & $\Delta$NEVPT2 (mE\textsubscript{h}) \\
\midrule
Trimethylamine N-oxide & 1.1 $\times$ 10$^{-13}$ & 0.99985 & $-$0.44 & --- & --- \\
1,4-cyclohexanedione & 2.1 $\times$ 10$^{-8}$ & 0.928 & $-$61.9 & --- & --- \\
SR4317 & 1.029 & 0.808 & $-$127.3 & $-$61.8 & $-$4.42 \\
Quinizarin, neutral & --- & 0.822 & --- & $-$54.3 & +5.50 \\
\bottomrule
\end{tabular}}
\end{table}
\subsubsection{Hardware runs with gate-matched controls}

\begin{table}[htbp]
\centering
\caption{IonQ Forte-1 at 2000 shots and ibm\_cleveland at 10 000 shots. Median of three configuration-recovery seeds, with the 16th and 84th percentiles of 12 multinomial resamples of the measured counts in brackets.}
\label{tab:AS16}
\fitwidth{\begin{tabular}{lccccc}
\toprule
System & Device & Frontier & Reference control & Identity control & Gain \\
\midrule
TPZ 1.85 \AA, CAS(15,12) & IonQ & 26.34 [26.21, 26.34] & 26.94 & 26.94 & +0.60 \\
TPZ 1.85 \AA, CAS(15,12) & IBM & 26.03 [25.78, 26.10] & 26.92 [26.91, 26.93] & 26.92 & +0.89 \\
TPZ separated, CAS(15,12) & IonQ & 41.38 [41.33, 41.86] & 45.72 & 45.72 & +4.35 \\
TPZ separated, CAS(15,12) & IBM & 41.31 [39.90, 42.09] & 45.52 [45.40, 45.60] & 45.72 & +4.21 \\
Quinizarin core, neutral, CAS(10,10) & IonQ & 76.41 [75.40, 77.15] & 80.41 & --- & +4.00 \\
Quinizarin core, neutral, CAS(10,10) & IBM & 63.01 [61.53, 64.67] & 79.11 [78.31, 79.66] & --- & +16.09 \\
Semiquinone, CAS(9,9) & IonQ & 68.40 [68.14, 68.40] & 69.29 & --- & +0.89 \\
Semiquinone, CAS(9,9) & IBM & 67.00 [66.88, 67.93] & 69.29 [69.28, 69.29] & --- & +2.28 \\
Semiquinone + O\textsubscript{2} 2.8 \AA, CAS(11,11) & IonQ & 141.06 & 142.01 & --- & +0.95 \\
Semiquinone + O\textsubscript{2} 2.8 \AA, CAS(11,11) & IBM & 140.15 [139.35, 140.59] & 141.48 [141.48, 141.72] & --- & +1.33 \\
Semiquinone + O\textsubscript{2} 3.6 \AA, CAS(11,11) & IonQ & 141.03 & 141.71 [141.68, 141.94] & --- & +0.67 \\
Semiquinone + O\textsubscript{2} 3.6 \AA, CAS(11,11) & IBM & 140.96 [140.92, 140.97] & 141.88 [140.88, 141.91] & --- & +0.91 \\
Semiquinone + O\textsubscript{2} 9.0 \AA, CAS(11,11) & IonQ & 140.91 & 141.80 & --- & +0.89 \\
Semiquinone + O\textsubscript{2} 9.0 \AA, CAS(11,11) & IBM & 140.80 [140.56, 140.91] & 141.59 [141.56, 141.68] & --- & +0.79 \\
\bottomrule
\end{tabular}}
\par\smallskip\footnotesize Errors in mE\textsubscript{h}. Brackets are omitted where all resamples returned the same value. The identity control carries no two-qubit gate and was run for the two tirapazamine systems only.
\end{table}
\subsubsection{Classical baselines at matched subspace dimension}

\begin{table}[htbp]
\centering
\caption{For every measured run, the selected-CI error with its cutoff tuned to the same dimension, and a top-weight benchmark obtained by diagonalizing in the determinants that carry the largest weight in the exact solution, with no optimality claim attached to it.}
\label{tab:AS17}
\fitwidth{\begin{tabular}{lcccccc}
\toprule
System & Device & Circuit & Dimension & SQD & Selected CI & Top-weight \\
\midrule
TPZ 1.85 \AA & IonQ & frontier & 9 & 26.22 & 23.24 & 18.55 \\
TPZ 1.85 \AA & IonQ & reference & 1 & 26.94 & 26.94 & 26.94 \\
TPZ 1.85 \AA & IBM & frontier & 48 & 25.61 & 17.52 & 10.40 \\
TPZ 1.85 \AA & IBM & reference & 24 & 26.91 & 18.23 & 14.05 \\
TPZ separated & IonQ & frontier & 28 & 41.23 & 33.97 & 25.17 \\
TPZ separated & IonQ & reference & 2 & 45.72 & 45.72 & 42.36 \\
TPZ separated & IBM & frontier & 100 & 36.37 & 22.99 & 12.14 \\
TPZ separated & IBM & reference & 36 & 45.33 & 30.61 & 23.61 \\
Quinizarin core, neutral & IonQ & frontier & 49 & 74.68 & 61.83 & 38.04 \\
Quinizarin core, neutral & IonQ & reference & 1 & 80.41 & 80.41 & 80.41 \\
Quinizarin core, neutral & IBM & frontier & 121 & 57.18 & 53.40 & 18.69 \\
Quinizarin core, neutral & IBM & reference & 16 & 77.84 & 71.03 & 55.41 \\
Semiquinone & IonQ & frontier & 3 & 68.14 & 69.28 & 64.99 \\
Semiquinone & IBM & frontier & 12 & 66.86 & 62.63 & 53.50 \\
Semiquinone & IBM & reference & 2 & 69.28 & 69.28 & 68.40 \\
Semiquinone + O\textsubscript{2} 2.8 \AA & IonQ & frontier & 2 & 141.06 & 142.01 & 85.24 \\
Semiquinone + O\textsubscript{2} 2.8 \AA & IBM & frontier & 18 & 139.26 & 132.51 & 63.53 \\
Semiquinone + O\textsubscript{2} 2.8 \AA & IBM & reference & 12 & 141.48 & 135.37 & 66.41 \\
Semiquinone + O\textsubscript{2} 3.6 \AA & IonQ & frontier & 2 & 141.03 & 141.93 & 81.34 \\
Semiquinone + O\textsubscript{2} 3.6 \AA & IBM & frontier & 20 & 140.78 & 132.38 & 58.44 \\
Semiquinone + O\textsubscript{2} 3.6 \AA & IBM & reference & 12 & 140.85 & 135.28 & 62.72 \\
Semiquinone + O\textsubscript{2} 9.0 \AA & IonQ & frontier & 3 & 140.91 & 141.79 & 69.29 \\
Semiquinone + O\textsubscript{2} 9.0 \AA & IBM & frontier & 7 & 140.56 & 138.19 & 64.34 \\
Semiquinone + O\textsubscript{2} 9.0 \AA & IBM & reference & 4 & 141.48 & 141.79 & 69.07 \\
\bottomrule
\end{tabular}}
\par\smallskip\footnotesize Errors in mE\textsubscript{h}. The three rows where the sampled subspace is more accurate than the classical selection are the IonQ frontier runs for the oxygen complexes, at dimensions two and three, where the selected-CI iteration collapses onto the reference determinant.
\end{table}
\subsubsection{Shot scaling on ibm\_cleveland}

\begin{table}[htbp]
\centering
\caption{The same circuits at three shot budgets, with the recovered subspace dimension in brackets.}
\label{tab:AS18}
\fitwidth{\begin{tabular}{lcccc}
\toprule
System & Circuit & 10 000 & 40 000 & 160 000 \\
\midrule
TPZ separated, CAS(15,12) & frontier & 36.37 [100] & 26.07 [276] & 18.07 [726] \\
TPZ separated, CAS(15,12) & reference & 45.33 [36] & 40.98 [112] & 28.57 [510] \\
Quinizarin core, neutral, CAS(10,10) & frontier & 57.18 [121] & 46.59 [324] & 17.33 [729] \\
Quinizarin core, neutral, CAS(10,10) & reference & 77.84 [16] & 49.92 [256] & 21.39 [625] \\
\bottomrule
\end{tabular}}
\par\smallskip\footnotesize Errors in mE\textsubscript{h}. Advantage at the three budgets: 8.96, 14.92 and 10.51 mE\textsubscript{h} for tirapazamine, and 20.66, 3.33 and 4.05 mE\textsubscript{h} for the quinone core.
\end{table}
\subsubsection{NEVPT2 window test}

\begin{table}[htbp]
\centering
\caption{Six- against ten-orbital windows from the same unrestricted natural orbitals, def2-SVP. The CASSCF rows optimize the orbitals; the CASCI rows keep them fixed, which allows the neutral and the semiquinone to be compared on equal terms.}
\label{tab:AS19}
\fitwidth{\begin{tabular}{lccccc}
\toprule
Molecule & Reference & 6 orbitals & 10 orbitals & $\Delta$ variational & $\Delta$ NEVPT2 \\
\midrule
SR4317 & CASSCF & $-$486.04171 & $-$486.10353 & $-$61.8 & $-$4.42 \\
Quinizarin, neutral & CASSCF & $-$833.72322 & $-$833.77760 & $-$54.3 & +5.50 \\
Quinizarin, neutral & CASCI & $-$833.69116 & $-$833.74197 & $-$50.8 & $-$0.34 \\
Quinizarin, semiquinone & CASCI & $-$833.69773 & $-$833.75688 & $-$59.2 & $-$2.32 \\
\bottomrule
\end{tabular}}
\end{table}
\subsubsection{Relative-energy errors on the tirapazamine path}

\begin{table}[htbp]
\centering
\caption{CAS(15e,13o), free radical as the reference. The exact column is the active-space full configuration interaction energy difference; the other columns are the errors in that difference. Conversion 1 mE\textsubscript{h} = 0.6275 kcal/mol.}
\label{tab:AS20}
\fitwidth{\begin{tabular}{lccccc}
\toprule
Point & Exact $\Delta$E (kcal/mol) & Noiseless frontier & IonQ frontier & IBM frontier & Absolute error, frontier (mE\textsubscript{h}) \\
\midrule
free & 0.00 & 0.00 & 0.00 & 0.00 & 53.05 / 53.18 / 50.91 \\
1.60 \AA & 3.01 & 3.38 & 3.38 & 4.57 & 58.43 / 58.57 / 58.20 \\
1.80 \AA & 17.05 & 11.70 & 10.87 & 9.51 & 71.69 / 70.51 / 66.06 \\
1.85 \AA & 9.23 & 13.51 & 11.93 & 10.09 & 74.57 / 72.19 / 66.98 \\
1.90 \AA & 4.48 & 12.96 & 11.94 & 9.67 & 73.70 / 72.21 / 66.32 \\
1.95 \AA & 0.33 & 12.56 & 10.17 & 4.02 & 73.06 / 69.38 / 57.31 \\
2.00 \AA & $-$3.37 & 12.43 & 11.78 & 7.29 & 72.85 / 71.96 / 62.52 \\
2.30 \AA & $-$16.21 & 12.80 & 10.74 & 8.15 & 73.44 / 70.30 / 63.90 \\
3.00 \AA & $-$24.30 & 13.39 & 13.31 & 8.91 & 74.39 / 74.39 / 65.11 \\
separated & $-$19.46 & 13.27 & 12.28 & 12.36 & 74.20 / 72.75 / 70.60 \\
\bottomrule
\end{tabular}}
\end{table}

\clearpage
\subsection{The two bond-stretching paths}

The two paths of the protonated tirapazamine radical are rigid displacements from a geometry optimized with GFN2-xTB. For each path the molecule is split at the bond to be stretched, the fragment that does not contain the ring is translated along the bond axis, and no other coordinate is relaxed. The C--NH\textsubscript{2} path is scanned at 1.35, 1.60, 1.90, 2.20, 2.60 and 3.00~\AA{} and the N--OH path at 1.40, 1.80, 2.40 and 3.00~\AA. The rigid construction is deliberate: the comparison is between two initial states at the same geometry in the same active space, and relaxing the path would change the Hamiltonian between the two members of a pair.

The active space of these calculations is CAS(11e,12o), built from the twelve natural orbitals of a broken-symmetry unrestricted solution that straddle the occupation crossing. The broken-symmetry solution is obtained by rotating the beta spin--orbital of the bond toward its antibonding partner by $\pi/4$ before the first iteration, followed by a stability analysis; at the equilibrium geometry the same solution is reached from the default guess.

\subsection{Equal subspace dimension by direct measurement}

The comparison at equal subspace dimension is made by target-dimension sampling with a local dimension correction, rather than by interpolating between runs at different Krylov depths. For a target dimension $d$, samples are drawn in geometrically growing batches from the Krylov states, the alpha and beta string sets are accumulated, and the Ritz energy is evaluated at the first batch for which the product of the two string-set sizes reaches $d$. Two targets are used, 2500 and 8000, with five seeds at each of two Krylov dimensions, and the sample count is capped at 400000.

The achieved dimension overshoots the target by a different amount for each initial state, so the comparison is corrected for that excess. The error varies with the dimension as a power law over this narrow range, and the exponent is fitted separately for each initial state from its own two targets; the fitted values lie between $-0.59$ and $-0.75$. The frontier error is then brought to the dimension the aufbau run reached. The correction spans a few percent of dimension and is not a change of Krylov depth. Table~\ref{tab:SIeqdim} gives every measured row, with the error of each initial state at each target and the change between them before and after the correction. The correction moves a row by 2.3 percentage points on average and by at most 8.0, and it reverses the sign of the change in three rows, so both columns are given. The achieved dimension of each run is in the deposited archive of Section~\ref{app:data}. One combination was not reached: in the CAS(15e,13o) window on the N--OH path the target of 8000 was not attained within 400000 samples, and that row is absent.

\begin{table}[htbp]
\centering
\caption{Equal-dimension comparison, every measured row. The sample count is grown until the product space first reaches the target dimension. The two initial states overshoot the target by different amounts. The uncorrected change compares the two errors as measured, at the dimensions each state actually reached. The adjusted change brings the frontier error to the aufbau dimension using the local power law fitted from that initial state's own two targets. The correction moves a row by 2.3 percentage points on average and by at most 8.0, and it reverses the sign of the change in three rows, so the two columns are given side by side. Errors in mE\textsubscript{h}.}
\label{tab:SIeqdim}
\fitwidth{\begin{tabular}{llcccccccc}
\toprule
window & bond, $r$ / \AA & $\gamma_0$ & $K$ & target & aufbau & frontier & uncorrected & adjusted \\
\midrule
CAS(11e,12o) & C--NH\textsubscript{2}, 3.00 & 0.371 & 2 & 2500 & 49.84 & 44.40 & $-10.9$\% & $-11.3$\% \\
 & C--NH\textsubscript{2}, 3.00 & 0.371 & 2 & 8000 & 21.08 & 18.15 & $-13.9$\% & $-12.2$\% \\
 & C--NH\textsubscript{2}, 3.00 & 0.371 & 3 & 2500 & 43.57 & 46.12 & $+5.9$\% & $+1.4$\% \\
 & C--NH\textsubscript{2}, 3.00 & 0.371 & 3 & 8000 & 22.87 & 20.84 & $-8.9$\% & $-7.5$\% \\
 & C--NH\textsubscript{2}, 2.20 & 0.678 & 2 & 2500 & 28.59 & 26.61 & $-6.9$\% & $-6.4$\% \\
 & C--NH\textsubscript{2}, 2.20 & 0.678 & 2 & 8000 & 13.10 & 12.17 & $-7.1$\% & $-12.6$\% \\
 & C--NH\textsubscript{2}, 2.20 & 0.678 & 3 & 2500 & 31.61 & 27.84 & $-11.9$\% & $-11.1$\% \\
 & C--NH\textsubscript{2}, 2.20 & 0.678 & 3 & 8000 & 14.56 & 13.53 & $-7.1$\% & $-6.5$\% \\
 & N--OH, 3.00 & 0.716 & 2 & 2500 & 25.62 & 22.60 & $-11.8$\% & $-7.4$\% \\
 & N--OH, 3.00 & 0.716 & 2 & 8000 & 13.07 & 11.94 & $-8.6$\% & $-11.8$\% \\
 & N--OH, 3.00 & 0.716 & 3 & 2500 & 26.69 & 25.70 & $-3.7$\% & $-1.8$\% \\
 & N--OH, 3.00 & 0.716 & 3 & 8000 & 13.97 & 13.00 & $-6.9$\% & $-5.9$\% \\
 & C--NH\textsubscript{2}, 1.35 & 0.826 & 2 & 2500 & 11.45 & 12.09 & $+5.6$\% & $+3.9$\% \\
 & C--NH\textsubscript{2}, 1.35 & 0.826 & 2 & 8000 & 6.02 & 6.12 & $+1.7$\% & $+1.9$\% \\
 & C--NH\textsubscript{2}, 1.35 & 0.826 & 3 & 2500 & 12.35 & 12.35 & $+0.0$\% & $-0.5$\% \\
 & C--NH\textsubscript{2}, 1.35 & 0.826 & 3 & 8000 & 5.83 & 5.98 & $+2.6$\% & $+1.1$\% \\
CAS(15e,13o) & C--NH\textsubscript{2}, 3.00 & 0.609 & 2 & 2500 & 3.17 & 2.87 & $-9.5$\% & $-4.6$\% \\
 & C--NH\textsubscript{2}, 3.00 & 0.609 & 2 & 8000 & 0.82 & 0.63 & $-23.2$\% & $-26.1$\% \\
 & C--NH\textsubscript{2}, 3.00 & 0.609 & 3 & 2500 & 2.68 & 2.74 & $+2.2$\% & $+0.8$\% \\
 & C--NH\textsubscript{2}, 3.00 & 0.609 & 3 & 8000 & 0.75 & 0.61 & $-18.7$\% & $-17.1$\% \\
 & N--OH, 3.00 & 0.970 & 2 & 2500 & 0.43 & 0.41 & $-4.7$\% & $-6.3$\% \\
 & N--OH, 3.00 & 0.970 & 3 & 2500 & 0.47 & 0.45 & $-4.3$\% & $-3.4$\% \\
 & C--NH\textsubscript{2}, 2.20 & 0.976 & 2 & 2500 & 1.49 & 1.48 & $-0.7$\% & $+5.1$\% \\
 & C--NH\textsubscript{2}, 2.20 & 0.976 & 2 & 8000 & 0.42 & 0.37 & $-11.9$\% & $-11.1$\% \\
 & C--NH\textsubscript{2}, 2.20 & 0.976 & 3 & 2500 & 1.48 & 1.49 & $+0.7$\% & $-2.6$\% \\
 & C--NH\textsubscript{2}, 2.20 & 0.976 & 3 & 8000 & 0.34 & 0.38 & $+11.8$\% & $+7.5$\% \\
 & C--NH\textsubscript{2}, 1.35 & 0.996 & 2 & 2500 & 0.82 & 0.74 & $-9.8$\% & $-7.5$\% \\
 & C--NH\textsubscript{2}, 1.35 & 0.996 & 2 & 8000 & 0.23 & 0.24 & $+4.3$\% & $+3.0$\% \\
 & C--NH\textsubscript{2}, 1.35 & 0.996 & 3 & 2500 & 0.84 & 0.83 & $-1.2$\% & $-1.3$\% \\
 & C--NH\textsubscript{2}, 1.35 & 0.996 & 3 & 8000 & 0.23 & 0.23 & $+0.0$\% & $+8.0$\% \\
\bottomrule
\end{tabular}}
\end{table}

\begin{table}[htbp]
\centering
\caption{Principal angles between the CAS(15e,13o) window of the projection rule and the CAS(11e,12o) window of the occupation-crossing rule, at the same geometry and in the same basis (def2-SVP). The last column is the weight of the bond-directed $\sigma$ and $\sigma^{*}$ target pair captured by each window, out of 2.}
\label{tab:SIangles}
\fitwidth{\begin{tabular}{llcccccccc}
\toprule
bond, $r$ / \AA & principal angles / degrees & bond weight \\
\midrule
C--NH\textsubscript{2}, 3.00 & 0.9, 6.4, 9.1, 11.2, 25.0, 79.7, 84.3, 85.8, 88.4, 89.6, 89.7, 90.0 & A 1.30, B 0.84 \\
N--OH, 3.00 & 0.2, 6.1, 8.0, 65.8, 82.1, 83.3, 85.2, 89.4, 89.6, 89.7, 90.0, 90.0 & A 1.34, B 0.77 \\
\bottomrule
\end{tabular}}
\end{table}

\begin{table}[htbp]
\centering
\caption{Bridge test. The selection rule of the CAS(11e,12o) window is held fixed and the basis is changed from 6-31G to def2-SVP, the basis of the hardware study, so that the two bodies of data can be compared. Weights are $\gamma_0$.}
\label{tab:SIbridge}
\fitwidth{\begin{tabular}{llcccccccc}
\toprule
 & \multicolumn{2}{c}{6-31G} & \multicolumn{2}{c}{def2-SVP} \\
\cmidrule(lr){2-3}\cmidrule(lr){4-5}
bond, $r$ / \AA & aufbau & frontier & aufbau & frontier \\
\midrule
C--NH\textsubscript{2}, 1.35 & 0.8255 & 0.8630 & 0.8390 & 0.8763 \\
C--NH\textsubscript{2}, 2.20 & 0.6776 & 0.8092 & 0.7014 & 0.8258 \\
C--NH\textsubscript{2}, 3.00 & 0.3711 & 0.7971 & 0.3871 & 0.8105 \\
N--OH, 3.00 & 0.7162 & 0.8025 & 0.7414 & 0.8174 \\
\bottomrule
\end{tabular}}
\end{table}

\subsection{The second active space and the angles between the two windows}

The control on the selection rule uses a second active space built by the rule of the hardware study: the orbitals of a restricted open-shell reference are ranked by their projection onto the symmetrically orthonormalized $2s$ and $2p$ orbitals of the two atoms of the scanned bond, and seven doubly occupied, one singly occupied and five virtual orbitals are kept, giving CAS(15e,13o) and 2208492 determinants at $S_z = 1/2$. The selected orbitals are not contiguous in the index of the reference, so the coefficient matrix is reordered into core, window and remainder before the configuration interaction is set up. At all four geometries at which it was built the exact state in this window has $\langle S^2 \rangle = 0.7500$.

The two windows are compared by their principal angles, obtained as the singular values of $C_A^{\dagger} S C_B$ with each set of columns orthonormalized in the overlap metric. Only three to five directions of twelve and thirteen are shared, so the two rules give largely different spaces, and the agreement of the result between them is not a consequence of their being nearly the same space.

At the same four geometries and in the same basis, the exact energies of the two windows are $-636.330577$ and $-636.223984$ hartree at 1.35~\AA, $-636.201291$ and $-636.033193$ at 2.20~\AA, $-636.179099$ and $-636.045716$ at 3.00~\AA{} on the C--NH\textsubscript{2} path, and $-636.366031$ and $-636.237273$ at 3.00~\AA{} on the N--OH path, the first of each pair being the CAS(11e,12o) window. The smaller window therefore recovers 107, 168, 133 and 129~mE\textsubscript{h} more correlation energy with one third of the determinants.

\subsection{Bridge test between the two bases}

The simulated sampling of the two paths uses the 6-31G basis and the hardware study uses def2-SVP, so the two bodies of data were produced from different Hamiltonians. In order to establish that the basis is not what separates them, the selection rule of the smaller window was held fixed and the basis changed to def2-SVP at four representative geometries. Every weight rises by 0.01 to 0.03 and the gain from the frontier state is unchanged within 0.01, so the contrast between the two paths survives the change: the separation between them is 0.237 in the first basis and 0.239 in the second.

Total energies in def2-SVP lie above those in 6-31G for this molecule, by about 0.2 hartree, although def2-SVP has 217 basis functions against 131. This is a property of the two basis families and not an error: the def2 family uses a looser core contraction. The same ordering is reproduced on water, where restricted Hartree--Fock gives $-75.98395$ hartree in 6-31G and $-75.96098$ in def2-SVP.

\subsection{Diagnostics along the two paths}

The unpaired-electron index is the measure of Head-Gordon, $\sum_i \min(n_i, 2-n_i)$, evaluated on the natural occupations of the active space. Over the ten geometries the linear fit of the aufbau weight on that index gives $R^2 = 0.986$ with a slope of $-0.2433$. The same index evaluated on the unrestricted natural occupations, which requires no configuration interaction, gives $R^2 = 0.770$ with a slope of $-0.1584$ and a residual standard deviation of 0.076. The spin contamination $\langle S^2 \rangle$ of the unrestricted solution gives $R^2 = 0.614$.

\subsection{Circuit resources of the simulated protocol}

Under the Jordan--Wigner mapping the CAS(11e,12o) Hamiltonian has 24 qubits and 29729 Pauli terms, of mean weight 8.93 and maximum weight 24. A first-order Trotter step compiled term by term, counting $2(w-1)$ two-qubit gates for a term of weight $w$ and before any routing overhead, therefore costs $4.7 \times 10^{5}$ two-qubit gates. That figure belongs to this one scheme and is not a lower bound over all methods of Hamiltonian simulation.

The preparation of the frontier state was transpiled for a heavy-hex coupling map. The aufbau determinant costs no two-qubit gate and has depth one. The frontier state of the four-orbital window has 24 nonzero amplitudes and compiles to 592 two-qubit gates at depth 2139, which is an upper bound set by a generic state-preparation routine rather than by a construction adapted to this state.

\clearpage
\subsection{Contents of the deposited archive}
\label{app:data}

The archive is deposited at figshare under DOI 10.6084/m9.figshare.35010892, released under CC BY 4.0 with the scripts under the MIT licence. It contains, for every system, the active-space Hamiltonian as one-electron and two-electron integral arrays with the core energy, the circuits in QPY format before and after transpilation, the measured counts from both devices, which for ibm\_cleveland are the raw shot records and for IonQ Forte-1 are counts reconstructed from the aggregated outcome probabilities that the service returns, the post-processing scripts, and the job records returned by the two services including the job identifiers and the per-circuit gate counts. It also contains the geometries of every scan point, the unrestricted natural orbital sets from which the quinizarin and semiquinone-oxygen active spaces are built, the diagnostic and multireference outputs, and the scripts that generate the tables of the main text and of this Supporting Information. The material of the two bond-stretching paths of the protonated radical is deposited in a folder of its own. It holds the CAS(11e,12o) window at each of the ten path points and the CAS(15e,13o) projection window at the four points where it was built, each as the one-electron and two-electron integrals with the core energy, together with the exact state in that window and the two initial states, so that the weights and the subspace measurements at equal dimension reported in the main text can be checked without repeating the diagonalization. It also holds the scan geometries, the broken-symmetry natural orbitals, the scripts of the direct measurement at equal subspace dimension, of the principal angles between the two windows and of the bridge test in the smaller basis, and the run records of each. The full doxorubicin structures and the spin populations of the reduced molecule are deposited with them, so that the restriction to the quinizarin core can be checked. The archive README gives the two commands that rebuild a quinone and a tirapazamine Hamiltonian from the deposited structures and orbitals; both reproduce the stored integrals exactly. The leading-determinant weights and natural occupations of the ground-state table are those printed by the unrestricted natural orbital and CASSCF runs deposited with it: the tirapazamine values in the UNO batch logs and the CASSCF log of the neutral molecule, and the quinizarin values in the corresponding logs for the two charge states of the core.

\clearpage
\bibliographystyle{unsrtnat}
\bibliography{refs}
\end{document}